\documentclass[letterpaper,twocolumn,10pt]{article}
\usepackage{usenix2019_v3}
\usepackage{amsmath,amssymb,booktabs,array,placeins,multirow}
\usepackage{graphicx,listings,tikz}
\usepackage{amsthm,enumitem}
\usepackage{algorithm}
\usepackage[noend]{algpseudocode}
\newtheorem{theorem}{Theorem}
\algrenewcommand\algorithmicindent{.9em}
\usetikzlibrary{arrows.meta,calc,patterns,decorations.pathmorphing}

\definecolor{cQubit}{HTML}{3B6FB6}
\definecolor{cGate}{HTML}{7B5EA7}
\definecolor{cPrep}{HTML}{2E9C9A}
\definecolor{cRoute}{HTML}{E07B39}
\definecolor{cDec}{HTML}{C8414B}
\definecolor{cFac}{HTML}{3E9651}
\definecolor{cClass}{HTML}{B8860B}
\definecolor{cGray}{HTML}{6B7280}
\definecolor{cBound}{HTML}{15803D}

\definecolor{kwStruct}{HTML}{1F3A93}
\definecolor{kwTime}{HTML}{8A8F99}
\definecolor{goldpad}{HTML}{C9A227}
\definecolor{chipdie}{HTML}{DCE3EA}
\definecolor{niobium}{HTML}{D9893A}
\definecolor{cellglass}{HTML}{0E1526}

\newcommand{\kG}[1]{{\color{cGate}\bfseries #1}}      %
\newcommand{\kP}[1]{{\color{cPrep!85!black}\bfseries #1}}   %
\newcommand{\kR}[1]{{\color{cRoute!90!black}\bfseries #1}}  %
\newcommand{\kD}[1]{{\color{cDec}\bfseries #1}}       %
\newcommand{\kF}[1]{{\color{cFac!85!black}\bfseries #1}}    %
\newcommand{\kC}[1]{{\color{cClass!85!black}\bfseries #1}}  %

\lstdefinelanguage{ftqvm}{
  sensitive=true,
  morekeywords=[1]{gadget,program,for,every,step,call,when,case,spans,spec,machine,resource,maintenance,background},
  morekeywords=[2]{H,S,Sdg,X,Z,CNOT,CZ,CY,measure,basis},
  morekeywords=[3]{request_ancilla,release_ancilla,count},
  morekeywords=[4]{route},
  morekeywords=[5]{decode_syndrome,rounds},
  morekeywords=[6]{request_magic,state,with},
  morekeywords=[7]{pauli_frame_update,parity},
  morekeywords=[8]{data,ancilla,c,syndrome},
  moredelim=[s][\color{kwTime}]{@}{ns},
  morecomment=[l]{\#}, commentstyle=\color{kwTime},
}
\lstdefinestyle{sysprog}{language=ftqvm,
  basicstyle=\fontsize{6}{7.2}\selectfont\ttfamily, columns=fullflexible, keepspaces=true,
  frame=single, rulecolor=\color{gray!60}, framesep=2pt,
  xleftmargin=3pt, xrightmargin=3pt, aboveskip=0pt, belowskip=0pt, upquote=true,
  keywordstyle=[1]{\color{kwStruct}\bfseries},
  keywordstyle=[2]{\color{cGate}\bfseries},
  keywordstyle=[3]{\color{cPrep!85!black}\bfseries},
  keywordstyle=[4]{\color{cRoute!90!black}\bfseries},
  keywordstyle=[5]{\color{cDec}\bfseries},
  keywordstyle=[6]{\color{cFac!85!black}\bfseries},
  keywordstyle=[7]{\color{cClass!85!black}\bfseries},
  keywordstyle=[8]{\color{cQubit}},
}

\tikzset{pics/scchip/.style={code={
  \fill[rounded corners=4pt, top color=gray!30, bottom color=gray!55] (0,0) rectangle (4,3);
  \fill[rounded corners=2pt, chipdie] (0.25,0.25) rectangle (3.75,2.75);
  \foreach \x in {0.45,0.80,...,3.6} {
    \fill[goldpad] (\x-0.09,2.79) rectangle (\x+0.09,2.94);
    \fill[goldpad] (\x-0.09,0.06) rectangle (\x+0.09,0.21);
  }
  \foreach \y in {0.55,0.9,...,2.5} {
    \fill[goldpad] (0.06,\y-0.09) rectangle (0.21,\y+0.09);
    \fill[goldpad] (3.79,\y-0.09) rectangle (3.94,\y+0.09);
  }
  \draw[goldpad!80!black, line width=1.3pt] (0.3,0.62) -- (3.7,0.62);
  \foreach \i in {0,...,4} \foreach \j in {0,1,2} {
    \pgfmathsetmacro{\qx}{0.7+0.65*\i} \pgfmathsetmacro{\qy}{1.25+0.5*\j}
    \ifnum\i<4 \fill[gray!55] (\qx+0.17,\qy-0.02) rectangle (\qx+0.48,\qy+0.02); \fi
    \ifnum\j<2 \fill[gray!55] (\qx-0.02,\qy+0.17) rectangle (\qx+0.02,\qy+0.33); \fi
    \fill[niobium] (\qx-0.15,\qy-0.035) rectangle (\qx+0.15,\qy+0.035);
    \fill[niobium] (\qx-0.035,\qy-0.15) rectangle (\qx+0.035,\qy+0.15);
  }
  \foreach \i in {0,...,4} {
    \pgfmathsetmacro{\qx}{0.7+0.65*\i}
    \draw[goldpad!70!black, line width=0.5pt, decorate, decoration={zigzag, amplitude=0.55mm, segment length=0.9mm}] (\qx+0.05,1.08) -- (\qx+0.05,0.68);
  }
}}}

\tikzset{pics/iontrap/.style={code={
  \fill[rounded corners=4pt, top color=gray!25, bottom color=gray!50] (0,0) rectangle (4,3);
  \fill[gray!75] (0.2,1.35) rectangle (3.8,1.65);
  \fill[goldpad!85] (0.2,1.66) rectangle (3.8,1.84);
  \fill[goldpad!85] (0.2,1.16) rectangle (3.8,1.34);
  \foreach \x in {0.2,0.55,...,3.6} {
    \fill[goldpad] (\x+0.02,1.88) rectangle (\x+0.32,2.55);
    \fill[goldpad] (\x+0.02,0.45) rectangle (\x+0.32,1.12);
  }
  \foreach \x in {0.75,1.0,1.25,1.5} {
    \shade[inner color=cyan!60!white, outer color=gray!75] (\x,1.5) circle (0.11);
    \shade[ball color=blue!70!cyan] (\x,1.5) circle (0.045);
  }
  \foreach \x in {2.55,2.8} {
    \shade[inner color=cyan!60!white, outer color=gray!75] (\x,1.5) circle (0.11);
    \shade[ball color=blue!70!cyan] (\x,1.5) circle (0.045);
  }
  \draw[violet!80, line width=2.4pt, opacity=0.45] (1.9,2.95) -- (2.68,1.5);
  \draw[violet!70, line width=0.7pt] (1.9,2.95) -- (2.68,1.5);
}}}

\tikzset{pics/atomarray/.style={code={
  \fill[rounded corners=4pt, cellglass] (0,0) rectangle (4,3);
  \fill[violet!60, opacity=0.25] (2.75,0.25) rectangle (3.85,2.75);
  \foreach \i in {0,...,5} \foreach \j in {0,...,4} {
    \pgfmathsetmacro{\ax}{0.35+0.42*\i} \pgfmathsetmacro{\ay}{0.45+0.5*\j}
    \ifnum\j=2 \else
      \shade[inner color=orange!90!yellow, outer color=cellglass] (\ax,\ay) circle (0.12);
      \fill[yellow!40!white] (\ax,\ay) circle (0.03);
    \fi
  }
  \foreach \i in {0,...,3} {
    \pgfmathsetmacro{\ax}{2.95+0.25*\i}
    \draw[red!70, opacity=0.6, line width=0.5pt] (\ax,0.15) -- (\ax,2.85);
    \shade[inner color=red!80!yellow, outer color=cellglass] (\ax,1.45) circle (0.12);
    \fill[yellow!40!white] (\ax,1.45) circle (0.03);
  }
  \draw[red!70, opacity=0.6, line width=0.5pt] (0.15,1.45) -- (3.85,1.45);
}}}

\tikzset{pics/board/.style={code={
  \fill[rounded corners=2pt, top color=green!45!black!75, bottom color=green!30!black!90] (0,0) rectangle (2.0,1.3);
  \foreach \y in {0.2,0.4,...,1.15} \fill[goldpad] (1.9,\y-0.04) rectangle (2.0,\y+0.04);
  \foreach \x in {0.4,0.55,...,1.55} { \fill[gray!75] (\x,0.17) rectangle (\x+0.06,0.25); \fill[gray!75] (\x,1.05) rectangle (\x+0.06,1.13); }
  \fill[black!85, rounded corners=1pt] (0.3,0.25) rectangle (1.75,1.05);
  \node[font=\footnotesize\bfseries, text=white, inner sep=0pt] at (1.025,0.65) {#1};
  \foreach \x/\y in {0.06/0.3, 0.06/0.6, 0.06/0.9} \fill[gray!35] (\x,\y) rectangle (\x+0.14,\y+0.08);
}}}

\tikzset{pics/rack/.style={code={
  \fill[rounded corners=2pt, black!80] (0,0) rectangle (1.9,2.5);
  \foreach \k in {0,1,2,3} {
    \pgfmathsetmacro{\yy}{0.12+0.58*\k}
    \fill[gray!25] (0.08,\yy) rectangle (1.82,\yy+0.5);
    \fill[blue!25!black] (0.15,\yy+0.18) rectangle (0.62,\yy+0.42);
    \fill[cyan!60] (0.19,\yy+0.25) rectangle (0.45,\yy+0.29);
    \foreach \x in {0.78,0.98} \shade[ball color=gray!60] (\x,\yy+0.25) circle (0.07);
    \fill[green!70!black] (1.16,\yy+0.38) circle (0.025);
    \fill[orange!80] (1.24,\yy+0.38) circle (0.025);
    \foreach \x in {1.36,1.5,1.64} { \fill[goldpad] (\x,\yy+0.18) circle (0.045); \fill[black!70] (\x,\yy+0.18) circle (0.018); }
  }
}}}

\newcommand{\figsub}{\fontsize{5.5}{6.2}\selectfont\color{black!62}}
\newcommand{\figwhere}{\mdseries\fontsize{5.7}{6.4}\selectfont\color{black!60}}

\newcommand{\ket}[1]{\lvert #1\rangle}
\hypersetup{hidelinks,pdftitle={FTCertQOS - A verified operating system for fault-tolerant quantum computers}}
\newcommand{\sys}{FTCertQOS}
\newcommand{\call}[1]{\texttt{#1}}
\newcommand{\us}{\ensuremath{\mu\mathrm{s}}}
\newcommand{\artifactfile}[1]{\nolinkurl{#1}}
\newcommand{\blackcircled}[1]{\ding{\numexpr181+#1\relax}}
\newcommand{\psRuns}{180}          %
\newcommand{\psPairs}{39}          %
\newcommand{\psGreedyDL}{21}       %
\newcommand{\vKernelLoc}{1,838}      %
\newcommand{\vSameLog}{928}        %

\newcommand{\exEvents}{160}        %

\newcommand{\evRepBenchmarks}{10}
\newcommand{\evRepWithKernel}{7}
\newcommand{\evRepRefused}{3}

\newcommand{\evSmallBenchmarks}{92}

\newcommand{\evStressBenchmarks}{8}

\newcommand{\evStressCalls}{576}

\newcommand{\evCalls}{12{,}935}

\newcommand{\evRunsWithKernel}{103}
\newcommand{\evBenchmarks}{110}

\newcommand{\evFactoryRequests}{2{,}250}

\newcommand{\evFactoryMaxRatio}{8.4\%}
\newcommand{\evFactoryKernelRuns}{300}

\newcommand{\evExMagicMeasured}{20.5\,\ensuremath{\mu}s}
\newcommand{\evExMagicBound}{20.6\,\ensuremath{\mu}s}
\newcommand{\evExAncillaMeasured}{161\,ns}
\newcommand{\evExAncillaBound}{162\,ns}
\newcommand{\evExFrameMeasured}{2.56\,\ensuremath{\mu}s}
\newcommand{\evExFrameBound}{3.32\,\ensuremath{\mu}s}

\newcommand{\gReactThreeMid}{11.9\,\ensuremath{\mu}s}
\newcommand{\gReactThreeTop}{47.7\,\ensuremath{\mu}s}
\newcommand{\gReactFiveMid}{79.5\,\ensuremath{\mu}s}
\newcommand{\gReactFiveTop}{123\,\ensuremath{\mu}s}

\newcommand{\gAssumptions}{26}
\newcommand{\gRows}{47}
\newcommand{\gShown}{16}

\newcommand{\lgKernelMaxQubits}{238}

\newcommand{\polWorkloads}{180}
\newcommand{\polProcesses}{1440}

\newcommand{\polSjfAdmitTurnaround}{18}

\newcommand{\mlSmallest}{17}   %
\newcommand{\mlLargest}{1{,}436}   %
\newcommand{\mlIonRun}{$4.7\times10^{-4}$}   %
\newcommand{\mlTransmonRun}{$1.2\times10^{-2}$}   %
\newcommand{\lerG}{15.5\,\us{}}   %
\newcommand{\lerExBurst}{128}   %
\newcommand{\lerExWait}{110\,\us{}}   %
\newcommand{\lerNoWait}{1.2\%}   %
\newcommand{\lerExBase}{50\%}   %
\newcommand{\lerExOurs}{1.2\%}   %
\newcommand{\lerZeroTwirl}{1.2\%}   %
\newcommand{\lerAtGTwirl}{20\%}   %
\newcommand{\lerCycleGood}{5.05\,\us{}}   %
\newcommand{\lerCycleSlow}{10.1\,\us{}}   %
\newcommand{\lerCycleGoodLer}{1.5\%}   %
\newcommand{\lerCycleSlowLer}{46\%}   %
\newcommand{\lerCycleRatio}{30}   %
\newcommand{\lerCycleRatioFive}{196}   %
\newcommand{\lerMixWorkloads}{600}   %
\newcommand{\lerMixProcs}{7{,}200}   %

\newcommand{\lerMixSmall}{4}   %
\newcommand{\lerMixLarge}{20}   %
\newcommand{\lerMixWorstBaseSmall}{9.5\%}   %
\newcommand{\lerMixWorstBaseLarge}{67\%}   %
\newcommand{\lerMixWorstOursHigh}{9.2\%}   %
\newcommand{\lerMixQueued}{4{,}754}   %
\newcommand{\mtGain}{2.9}   %
\newcommand{\mtGainSmall}{2.2}   %
\newcommand{\mtGainBest}{3.3}   %
\newcommand{\mtGainBestN}{16}   %
\newcommand{\mtGainBase}{4.7}   %
\newcommand{\mtFacN}{16}   %
\newcommand{\mtFacOne}{1.2}   %
\newcommand{\mtFacTwo}{2.2}   %
\newcommand{\mtFacFour}{3.7}   %
\newcommand{\mtFacEight}{3.9}   %
\newcommand{\mtDecHalf}{3.5}   %
\newcommand{\mtDecQuarter}{1.7}   %
\newcommand{\scaleQubits}{1{,}436}   %
\newcommand{\scaleProcs}{16}   %
\newcommand{\mtFacSjfOne}{1.2}   %
\newcommand{\lerCapBlocks}{393}   %
\newcommand{\lerCapAtTwirl}{123}   %
\newcommand{\lerCapRunTwirl}{52}   %

\newcommand{\repLerPapers}{nine}   %
\newcommand{\repLerMaxDiff}{12}   %
\newcommand{\repLerWithinFive}{eight}   %
\newcommand{\repLerMaxFree}{four}   %
\newcommand{\repLerMemoryPaper}{0.171\%}   %
\newcommand{\repLerMemoryModel}{0.179\%}   %
\newcommand{\repLerLdpcPaper}{1.12\%}   %
\newcommand{\repLerLdpcModel}{1.13\%}   %
\newcommand{\repLerMemoryLambdaPaper}{2.04}   %
\newcommand{\repLerMemoryLambdaModel}{1.90}   %
\newcommand{\repLerAtomBellPopPaper}{0.95}   %
\newcommand{\repLerAtomBellPopModel}{0.949}   %

\date{}
\title{\Large\bf FTCertQOS - A verified operating system for fault-tolerant quantum computers}
\author{
{\rm John Zhuoyang\ Ye}\\University of California, Los Angeles
\and {\rm Junyi\ Liu}\\University of Maryland, College Park
\and {\rm Xiaodi Wu}\\University of Maryland, College Park
\and {\rm Jens Palsberg}\\University of California, Los Angeles
\and {\rm Ke Sun}\\University of California, Berkeley
\and {\rm Hartmut H\"affner}\\University of California, Berkeley}
\begin{document}
\maketitle
\begin{abstract}
Fault-tolerant quantum computation faces a system-level challenge. A large-scale fault-tolerant quantum computer requires a complex hybrid classical-quantum control system that not only executes correctly, but also responds fast and on time. A slow schedule makes encoded qubits idle, and the logical error rate (LER) rises. We present \sys{}, a verified operating system for fault-tolerant quantum computers, to address this challenge. We make \sys{} a microkernel of \vKernelLoc{} lines of C that manages processes, qubit memory, fault-tolerance services, classical memory and classical traffic. We formalize four main properties of \sys{} in Lean and prove them: no deadlock, no starvation, on-time fault tolerance, and refinement of the C kernel. Since no such large-scale quantum computer exists yet, we build a novel full-stack digital design system for three kinds of quantum hardware to evaluate \sys{}. In evaluation, each of the \evCalls{} system calls with a proved latency bound finishes within its bound, across published experiments, small programs on seven hardware designs, and stress tests. In simulation, \sys{} completes workloads \mtGain{}$\times$ sooner than exclusive use of the machine, and no reserving process waits longer than in its exclusive run. \sys{} already scales to \scaleProcs{} concurrent processes on \scaleQubits{} physical qubits, where the worst code block has a logical error rate of \mlIonRun{} per round on trapped ions. We also publish an interactive website, \url{https://quantumos.it.com}, to illustrate \sys{} and our full-stack digital design system.
\end{abstract}
\section{Introduction}
\label{sec:intro}
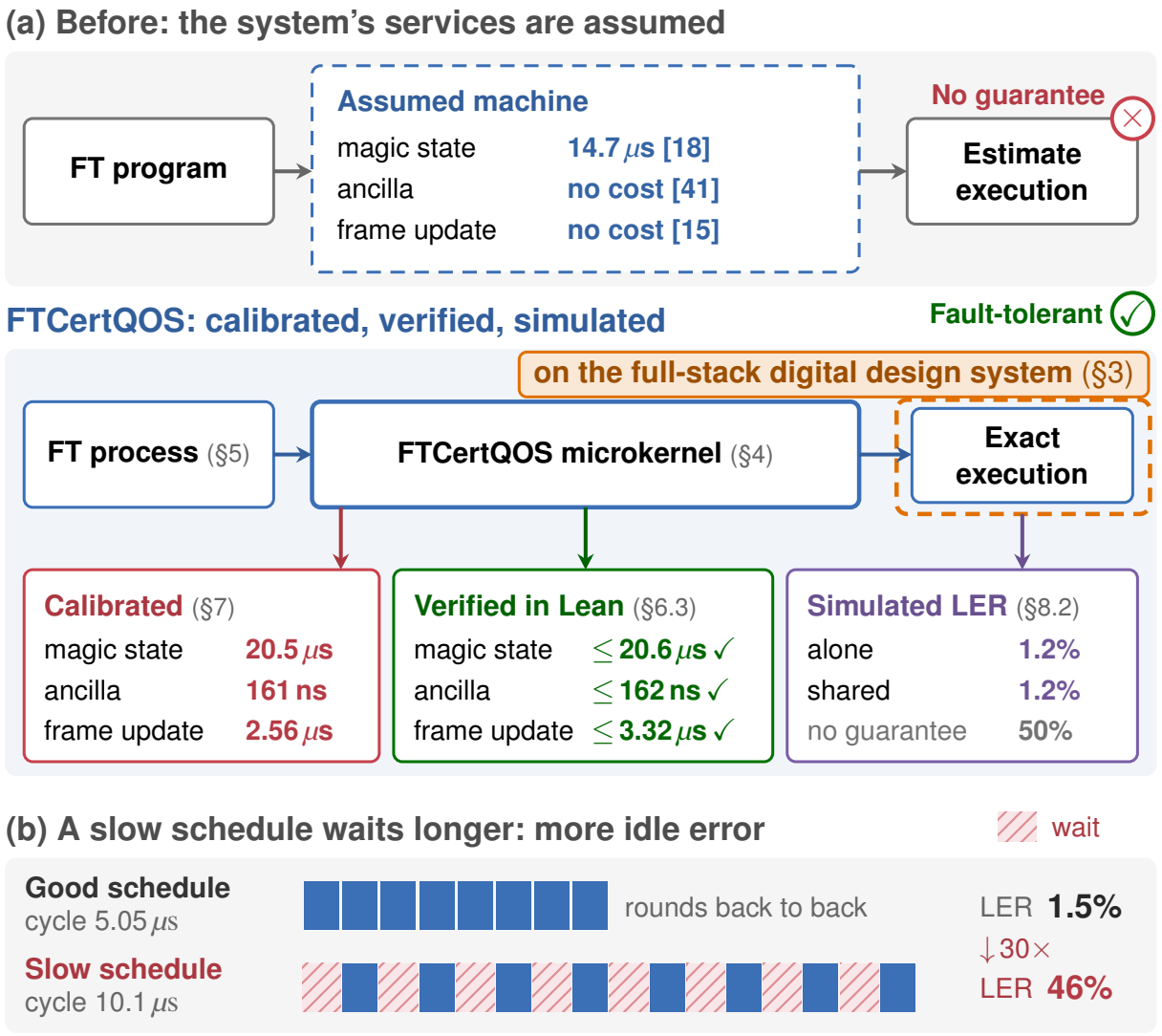
\begin{figure}[t]
\centering
\resizebox{\columnwidth}{!}{\colorlet{avAssume}{cQubit}
\colorlet{avMeasure}{cDec}
\colorlet{avProved}{green!45!black}
\colorlet{avSim}{cGate}
\colorlet{avSystem}{orange!88!black}
\begin{tikzpicture}[x=1pt,y=1pt,font=\sffamily\fontsize{6.3}{7.1}\selectfont,
  lane/.style={anchor=west,inner sep=0pt,font=\sffamily\bfseries\fontsize{7.6}{8.6}\selectfont},
  bx/.style={draw=#1,fill=white,rounded corners=1.8pt,line width=.6pt,inner sep=0pt,outer sep=0pt,align=center,anchor=north west,
    font=\sffamily\bfseries\fontsize{6.6}{7.4}\selectfont},
  go/.style={-{Stealth[length=3.3pt,width=3.4pt]},draw=#1,line width=.8pt},
  row/.style={anchor=base west,inner sep=0pt,align=left},
  val/.style={anchor=base west,inner sep=0pt,align=left,font=\sffamily\bfseries\fontsize{6.3}{7.1}\selectfont},
  head/.style={anchor=base west,inner sep=0pt,font=\sffamily\bfseries\fontsize{6.6}{7.4}\selectfont},
  badge/.style={circle,draw=#1,fill=white,text=#1,line width=.8pt,minimum size=8.6pt,inner sep=0pt,font=\sffamily\fontsize{7.6}{8}\selectfont},
  verdict/.style={anchor=south east,inner sep=0pt,font=\sffamily\bfseries\fontsize{6.3}{7.1}\selectfont,text=#1}]

\fill[black!4,rounded corners=2.4pt] (0,-9) rectangle (240,-58);
\node[lane,text=black!70] at (0,-3.5) {(a) Before: the system's services are assumed};
\node[bx=black!55,minimum width=52pt,minimum height=22pt] at (4,-23) {FT program};
\node[bx=avAssume,densely dashed,minimum width=114pt,minimum height=43pt] at (64,-12) {};
\node[head,text=avAssume!85!black] at (69,-21.5) {Assumed machine};
\foreach \y/\name/\value in {
  -31/magic state/{14.7\,\ensuremath{\mu}s~\cite{gidney2025factor2048bitrsa}},
  -39.5/ancilla/{no cost~\cite{Litinski_2019}},
  -48/frame update/{no cost~\cite{fowler2012surface}}}{
  \node[row] at (69,\y) {\name};
  \node[val,text=avAssume!90!black] at (117,\y) {\value};}
\node[bx=black!55,minimum width=48pt,minimum height=22pt] at (188,-23) {Estimate\\execution};
\node[badge=avMeasure] at (235,-23) {$\times$};
\node[verdict=avMeasure!90!black] at (229.5,-21.4) {No guarantee};
\draw[go=black!60] (56,-34)--(64,-34);
\draw[go=black!60] (178,-34)--(188,-34);

\begin{scope}[yshift=5pt]
\fill[cQubit!7,rounded corners=2.4pt] (0,-76) rectangle (240,-165);
\node[lane,text=cQubit!85!black] at (0,-70.5) {\sys{}: calibrated, verified, simulated};
\node[badge=avProved] at (235,-68.6) {\checkmark};
\node[anchor=east,inner sep=0pt,font=\sffamily\bfseries\fontsize{6.3}{7.1}\selectfont,text=avProved!90!black] at (229,-68.6) {Fault-tolerant};
\node[bx=cQubit,minimum width=52pt,minimum height=22pt] at (4,-87) {FT process {\figwhere(\S\ref{sec:processes})}};
\node[bx=cQubit,line width=.9pt,minimum width=114pt,minimum height=22pt] at (64,-87) {\sys{} microkernel {\figwhere(\S\ref{sec:design})}};
\node[bx=cQubit,minimum width=46pt,minimum height=19.6pt] at (189,-88.4) {Exact\\execution};
\draw[draw=avSystem,densely dashed,rounded corners=2.2pt,line width=.9pt] (185.8,-86.6) rectangle (238.6,-110.4);
\node[anchor=south east,fill=avSystem!16,draw=avSystem,line width=.6pt,rounded corners=1.6pt,inner xsep=3pt,inner ysep=1.7pt,
  font=\sffamily\bfseries\fontsize{6.9}{7.6}\selectfont,text=avSystem!70!black] at (238.6,-86.3)
  {on the full-stack digital design system {\mdseries(\S\ref{sec:system})}};
\draw[go=cQubit!85!black] (56,-98)--(64,-98);
\draw[go=cQubit!85!black] (178,-98)--(189,-98);
\node[bx=avMeasure,minimum width=74pt,minimum height=40pt] at (4,-122) {};
\node[bx=avProved,minimum width=79pt,minimum height=40pt] at (81,-122) {};
\node[bx=avSim,minimum width=73pt,minimum height=40pt] at (163,-122) {};
\node[head,text=avMeasure!85!black] at (8,-131.5) {Calibrated {\figwhere(\S\ref{sec:calibration})}};
\node[head,text=avProved!85!black] at (85,-131.5) {Verified in Lean {\figwhere(\S\ref{sec:ft})}};
\node[head,text=avSim!85!black] at (167,-131.5) {Simulated LER {\figwhere(\S\ref{sec:eval-ler})}};
\foreach \y/\name/\measured/\bound in {
  -140.5/magic state/\evExMagicMeasured/\evExMagicBound,
  -149/ancilla/\evExAncillaMeasured/\evExAncillaBound,
  -157.5/frame update/\evExFrameMeasured/\evExFrameBound}{
  \node[row] at (8,\y) {\name};
  \node[val,text=avMeasure!90!black] at (50,\y) {\measured};
  \node[row] at (85,\y) {\name};
  \node[val,text=avProved!90!black] at (122,\y) {$\le$\,\bound\,\checkmark};}
\node[row] at (167,-140.5) {alone};
\node[val,text=avSim!90!black] at (211,-140.5) {\lerNoWait};
\node[row] at (167,-149) {shared};
\node[val,text=avSim!90!black] at (211,-149) {\lerExOurs};
\node[row,text=black!55] at (167,-157.5) {no guarantee};
\node[val,text=black!55] at (211,-157.5) {\lerExBase};
\draw[go=avMeasure!85!black] (70,-109)--(70,-122);
\draw[go=avProved!85!black] (121,-109)--(121,-122);
\draw[go=avSim!85!black] (212,-110.4)--(212,-122);
\end{scope}

\begin{scope}[yshift=5pt]
\fill[black!4,rounded corners=2.4pt] (0,-182) rectangle (240,-218.5);
\node[lane,text=black!70] at (0,-176.5) {(b) A slow schedule waits longer: more idle error};
\fill[avMeasure!13] (207,-178.6) rectangle (215,-172.4);
\fill[pattern=north east lines,pattern color=avMeasure!60] (207,-178.6) rectangle (215,-172.4);
\node[row,text=avMeasure!85!black] at (218,-177.6) {wait};
\node[head,text=black!80] at (4,-190.2) {Good schedule};
\node[row,text=black!60] at (4,-197) {cycle \lerCycleGood};
\foreach \i in {0,...,7}{\fill[cQubit] (62+8*\i+.4,-197) rectangle (62+8*\i+7.6,-187);}
\node[row,text=black!60] at (129,-194.2) {rounds back to back};
\node[row,text=black!60] at (203,-194.2) {LER};
\node[val,text=black!85,font=\sffamily\bfseries\fontsize{7.6}{8.4}\selectfont] at (217,-194.4) {\lerCycleGoodLer};
\node[head,text=avMeasure!85!black] at (4,-207.2) {Slow schedule};
\node[row,text=black!60] at (4,-214) {cycle \lerCycleSlow};
\foreach \i in {0,...,7}{
  \fill[avMeasure!13] (62+16*\i,-214) rectangle (62+16*\i+8,-204);
  \fill[pattern=north east lines,pattern color=avMeasure!60] (62+16*\i,-214) rectangle (62+16*\i+8,-204);
  \fill[cQubit] (62+16*\i+8.4,-214) rectangle (62+16*\i+15.6,-204);}
\node[row,text=avMeasure!85!black] at (203,-211.2) {LER};
\node[val,text=avMeasure!90!black,font=\sffamily\bfseries\fontsize{7.6}{8.4}\selectfont] at (217,-211.4) {\lerCycleSlowLer};
\node[row,text=avMeasure!85!black] at (203,-202.9) {$\downarrow$\,\lerCycleRatio$\times$};
\end{scope}
\end{tikzpicture}}
\caption{Prior work and \sys{} (a); a slow schedule (b).}
\label{fig:teaser}
\end{figure}
\begin{figure*}[t]
\centering
\resizebox{\textwidth}{!}{\input{Figures/overview}}
\caption{The pipeline of \sys{}.}
\label{fig:overview}
\end{figure*}

A quantum computer can potentially run powerful algorithms that are far beyond the capability of its classical counterparts, such as simulating molecules and breaking RSA-2048~\cite{reiher2017,shor1997}. However, these promises do not come true today, because existing quantum hardware is noisy and cannot sustain long computations~\cite{preskill2018}. To overcome quantum noise, Shor, Preskill and others proposed quantum error correction (QEC), in which multiple qubits form a code block that protects the fragile quantum information~\cite{shor1995scheme,gottesman1997stabilizer}. The resulting theory of fault-tolerant (FT) quantum computation shows that, with extra resources, errors can be suppressed exponentially~\cite{shor1996fault,aharonov1997fault,knill1998resilient,preskill1998reliable}. Its measure is the \emph{logical error rate} (LER): an LER of $10^{-3}$ means that about 1,000 logical operations can run reliably.

Recent experimental breakthroughs have brought large-scale FT quantum computing closer to realization. Frontier quantum physics labs have demonstrated the components that FT quantum hardware needs: logical memories below threshold~\cite{google2025below}, transversal gates and lattice surgery~\cite{bluvstein2024logical,besedin2026surgery,lacroix2025colour}, real-time decoding~\cite{caune2026realtime}, and magic-state factories~\cite{sales2025distillation,rosenfeld2026cultivation}.

Despite rigorous theoretical proposals for large-scale fault-tolerant quantum computers and recent progress in experiments, useful fault-tolerant quantum computers are still far out of reach. One reason is that fault-tolerant computation is not achieved by a conceptual QEC code and a decoder alone: \emph{we also need a powerful system that actually implements these ideas}. We do not have such a system yet.

Thus, actually implementing such a machine, with thousands or millions of qubits, also needs system-level innovation. It must be a classical-quantum hybrid system, in which classical controllers decode the errors and feed corrections back in real time. Previous literature that estimates the resources for breaking 2,048-bit RSA typically assumes an ideal system. Gidney and Eker{\aa} estimated eight hours on 20 million noisy qubits if the machine completed one error-correction cycle every microsecond, reacted to a measurement within 10\,\us{}, at an LER of $10^{-15}$ per logical qubit per cycle~\cite{gidney2021how,gidney2025factor2048bitrsa}. Cain et al.\ estimate 97 days on about 102,000 neutral atoms, assuming a 1\,ms stabilizer measurement cycle and an LER of $10^{-11}$ per code block per cycle~\cite{cain2026shor}. For trapped ions, IonQ's Walking Cat architecture runs 110 logical qubits on 2,514 physical qubits, assuming 200\,\us{} operations, one extra cycle to decode and an LER of $10^{-10}$ per cycle~\cite{tripier2026walkingcat}.

Clearly, these estimates hold only if we can really build a full operating system that fulfills their assumptions. Hardware and resource contention can make the assumptions wrong (Figure~\ref{fig:teaser}(a), \S\ref{sec:eval-gaps}): on our models of the control system, a reaction takes \gReactThreeMid{} to \gReactFiveTop{} where 10\,\us{} is assumed. A slowdown costs reliability, not only time: when every syndrome round of a distance-three memory waits one round time, its LER rises \lerCycleRatio{}-fold on our transmon model (Figure~\ref{fig:teaser}(b)), and \lerCycleRatioFive{}-fold at distance five. In this research, we fill this urgent gap and address the following research question:

\begin{quote}
\emph{How to build an operating system that fulfills these promises and supports large-scale fault-tolerant quantum computation with low logical error rate?}
\end{quote}

Our first insight is inspired by the design of classical operating systems: \emph{the operating system should set a common and clear abstract interface at the boundary between the software stack and the hardware control system.} The system-level services are common to all hardware implementations~\cite{Litinski_2019,beverland2022assessing,vandam2023azure,harrigan2024qualtran}: fresh ancilla qubits, routes that bring encoded qubits together, a decoder, a factory that delivers magic states, and classical links. So, similar to a classical OS, the quantum operating system models, allocates and shares hardware resources. Such an interface not only makes programs portable across hardware, but also makes every service's overhead explicit, to be calibrated and verified.

\emph{But what is the conceptual difference from a classical operating system such that we really need an entirely new system?} A waiting classical process costs nothing: late service only delays it. A quantum process's context is fragile and cannot be saved, and we argue that the OS is responsible for immediate fault-tolerance service, requested or not, during complex resource allocation and scheduling. We assume a correct fault-tolerant software stack; what is left is the system's responsibility. A program can wait for a magic state while its data qubits still need syndrome rounds and decoding. Our second insight is to state this responsibility as a contract with a deadline: a code block's \emph{maintenance contract} prices its syndrome rounds and decoding, and its \emph{fault-tolerant deadline} is the longest it may go without a round.

This sets three requirements. \blackcircled{1}~\emph{Fault-tolerance services as system calls:} a program must be able to request each of these services. \blackcircled{2}~\emph{Hardware portability:} the same request and scheduling rules on every machine, whether a coupler, a tweezer or a shuttle brings two qubits together (Figure~\ref{fig:calls}(b)). \blackcircled{3}~\emph{Timely service under sharing:} a process can stop issuing instructions, but its qubits keep generating work with deadlines, and a missed round breaks its protection.

\begin{figure}[t]
\centering
\resizebox{\columnwidth}{!}{\colorlet{fqProved}{green!45!black}
\begin{tikzpicture}[x=1pt,y=.8pt,font=\sffamily\fontsize{6.3}{7.1}\selectfont,
  textnode/.style={align=center,inner sep=0pt},
  rowname/.style={anchor=west,align=left,inner sep=0pt,font=\sffamily\fontsize{7.6}{8.6}\selectfont},
  where/.style={font=\sffamily\fontsize{6.3}{7.1}\selectfont,text=black!60},
  yes/.style={circle,draw=green!50!black,text=green!45!black,line width=.8pt,minimum size=9.2pt,inner sep=0pt,font=\sffamily\fontsize{8}{9}\selectfont},
  no/.style={circle,draw=cDec,text=cDec,line width=.8pt,minimum size=9.2pt,inner sep=0pt,font=\sffamily\fontsize{8}{9}\selectfont}]
\node[rowname,font=\sffamily\bfseries\fontsize{7.6}{8.6}\selectfont] at (2,-9) {System};
\node[textnode] at (142,-9) {\textbf{QOS}\\\cite{giortamis2024qos}};
\node[textnode] at (167,-9) {\textbf{HyperQ}\\\cite{tao2025quantum}};
\node[textnode] at (194,-9) {\textbf{Maurya}\\et al.~\cite{maurya2026decoders}};
\node[textnode,font=\sffamily\bfseries\fontsize{6.8}{7.6}\selectfont,text=cQubit!85!black] at (225,-9) {FTCert\\QOS};
\fill[fqProved!9,rounded corners=2pt] (0,-100.5) rectangle (210,-117);
\draw[black!60] (0,-21.5)--(240,-21.5);
\foreach \y in {-40.5,-55.5,-70.5,-85.5}{\draw[black!25,line width=.35pt] (0,\y)--(210,\y);}
\draw[black!60,line width=.5pt] (0,-100.5)--(210,-100.5);
\draw[fqProved!55,line width=.35pt] (0,-117)--(210,-117);
\node[rowname] at (2,-33) {Multi-process {\figwhere(\S\ref{sec:processes})}};
\node[rowname] at (2,-48) {Schedules classical control {\figwhere(\S\ref{sec:order})}};
\node[rowname] at (2,-63) {Schedules quantum control {\figwhere(\S\ref{sec:order})}};
\node[rowname] at (2,-78) {Hardware portable {\figwhere(\S\ref{sec:design})}};
\node[rowname] at (2,-93) {Fault-tolerant services {\figwhere(\S\ref{sec:design})}};
\node[rowname,font=\sffamily\bfseries\fontsize{7.6}{8.6}\selectfont,text=fqProved!85!black] at (2,-108.7) {Verified kernel rules {\figwhere\mdseries(\S\ref{sec:verification})}};
\foreach \x/\y in {142/-33,167/-33,194/-48,142/-63,167/-63,194/-93}{\node[yes] at (\x,\y) {\checkmark};}
\foreach \x/\y in {194/-33,142/-48,167/-48,194/-63,142/-78,167/-78,194/-78,142/-93,167/-93,
                   142/-108.7,167/-108.7,194/-108.7}{\node[no] at (\x,\y) {$\times$};}
\foreach \y in {-33,-48,-63,-78,-93,-108.7}{\node[yes] at (225,\y) {\checkmark};}
\draw[green!50!black,rounded corners=3pt,line width=.8pt] (211,3) rectangle (239.5,-118);
\end{tikzpicture}}
\caption{Features reported by prior systems.}
\label{fig:comparison}
\end{figure}

\sys{} meets these requirements with a hardware-independent microkernel (Figure~\ref{fig:overview}). Decoding, the factory's circuit and the device drivers sit outside the kernel: a machine declaration gives each service a time and a capacity, which calibration measures. Figure~\ref{fig:comparison} compares it with prior systems. 

\sys{} makes the following contributions.
\begin{description}[nosep,leftmargin=1em]

\item[A full-stack digital design system.] It runs three kinds of control systems cycle by cycle (\S\ref{sec:system}). On it we reproduce \evRepBenchmarks{} published experiments and check \evCalls{} proved bounds (\S\ref{sec:evaluation}).
\item[The first complete OS design.] To our knowledge, the first complete operating system design for fault-tolerant quantum computers, from system calls to firmware (\S\ref{sec:design}, \S\ref{sec:processes}).
\item[Verifiable fault-tolerant service overhead.] We prove that a process that reserves never misses its fault-tolerant deadline, and bound magic-state latency (\S\ref{sec:ft}).
\end{description}

\begin{figure*}[t]
\centering
\resizebox{\textwidth}{!}{\input{Figures/syscalls}}
\caption{The FT execution interface: its seven system calls (a), one call on three machines (b), and a program below it (c).}
\label{fig:calls}
\end{figure*}

\section{Background}
\label{sec:background}
A quantum error-correcting (QEC) code encodes \emph{logical qubits} in a \emph{QEC code block}, or \emph{code block}, of noisy physical qubits. A surface-code block of distance $d$ holds one logical qubit in about $2d^2$ physical qubits~\cite{fowler2012surface,horsman2012lattice}; there are also denser codes that hold several logical qubits in one code block. When a QEC code block is allocated and maintained by the OS, each \emph{syndrome round} measures its checks. A classical \emph{decoder} infers the likely errors from the syndromes of many rounds and records its correction in a \emph{Pauli frame}. If it falls behind, the backlog of undecoded rounds grows without bound~\cite{terhal2015quantum}. Logical gates act on whole code blocks. A $T$ gate also consumes a \emph{magic state}, which a \emph{factory} prepares by distillation or cultivation~\cite{litinski2019magic,gidney2024cultivation}. Magic-state preparation can fail, so a program may wait a variable time for one. Its code blocks still need rounds and decoding meanwhile. Idle qubits decohere, so a wait between rounds raises a code block's \emph{logical error rate} (LER). An LER of $10^{-3}$ means that the machine can run about 1,000 logical operations reliably; the resource estimates of \S\ref{sec:intro} assume $10^{-10}$ to $10^{-15}$ per cycle.

A companion FT compiler gives these services one execution interface. Its flat program form, QSysASM, lists physical instructions and seven system calls. Figure~\ref{fig:calls}(a) draws what each call does, and Figure~\ref{fig:calls}(b) shows one of them, \call{route}, on three modeled machines. \sys{} keeps this vocabulary and makes it executable.
\section{Full-stack digital design system}
\label{sec:system}
No fault-tolerant machine exists yet at the scale and mix of services we study, so we build a \emph{full-stack digital design system}. Given a hardware design and a program, our full-stack digital design system can simulate the execution of that program on three different kinds of hardware: superconducting transmons~\cite{krantz2019quantum,google2025below}, trapped ions~\cite{bruzewicz2019trapped} and neutral atoms~\cite{bluvstein2024logical}. We call it the \emph{design system}, and a machine built in it a \emph{model}. The design system executes the RISC-Q control programs on the mainboard's cores cycle by cycle. Beyond the DACs and ADCs it models the QPU's timing: each operation has a location and a parameterized duration, and neither an analog signal nor a quantum state is simulated. One such execution is a \emph{run}. It \emph{conforms} when every pulse, measurement and classical update falls inside the time window of its statement.

\paragraph{QPU, mainboard and user interface.}
The \emph{QPU} is the quantum part: the qubits and what acts on them directly, a chip, an ion trap or an atom array. The \emph{mainboard} is the classical control system: RISC-Q boards~\cite{riscq2025} with their control, decoder and Pauli-frame cores, their DACs, ADCs and serial links, and the processor that runs the kernel. Users work through a user interface, \emph{FTCertQOSBash}, which also shows the logical bits a process reads out. \emph{Full stack} means all three.
\paragraph{General hardware control system based on RISC-Q.}
Figure~\ref{fig:calls}(c) follows one QSysASM program down the stack: four of its statements are lowered to transmon, QCCD and neutral-atom assembly, with the models' durations, and one level below, one transmon control core issues a \texttt{cz} with \ifaceWords{} RISC-Q instructions. The kernel schedules the program's statements into a timetable. A \emph{lowering} translates the timetable into the QPU's \emph{assembly}, the instruction set of its physical qubits: transmon, QCCD (compiled as in QCCDCert~\cite{qccdcert}) or neutral-atom assembly. RISC-Q sits one level below it. Each control core runs a RISC-Q control program that issues the assembly instructions as timed register writes. A Lean model executes this program at 2\,ns per clock cycle. We build two decoders: union-find~\cite{delfosse2021almost,liyanage2023scalable}, compiled from C, and a lookup table for at most ten checks.

\section{Design of \sys{}}
\label{sec:design}
\begin{figure*}[t]
\centering
\resizebox{\textwidth}{!}{\input{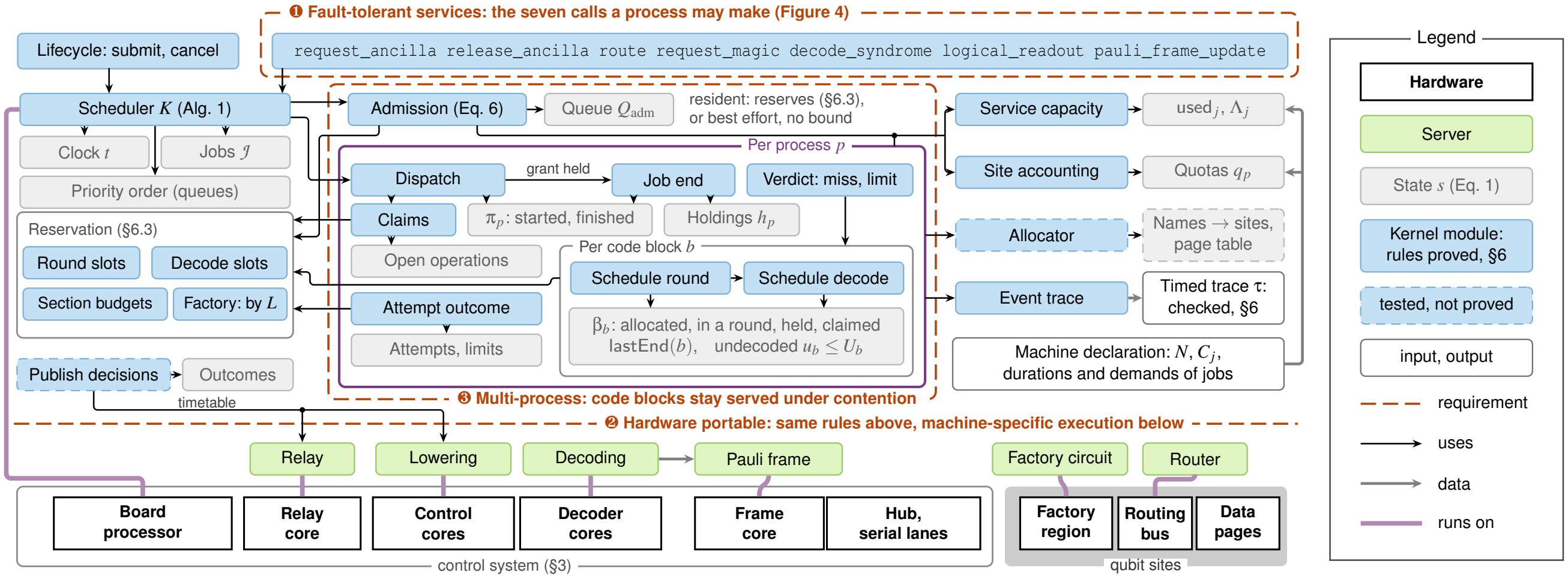}}
\caption{System architecture of the \sys{} kernel.}
\label{fig:kernel}
\end{figure*}
Figure~\ref{fig:overview} gives the pipeline: users submit programs in FTCertQOSBash, programs become processes, the microkernel schedules them, a lowering turns its timetable into firmware, and the design system executes it (dashed). Figure~\ref{fig:kernel} maps its parts to the three requirements of \S\ref{sec:intro}: a process requests one of seven services (\blackcircled{1}), the same kernel schedules the work on every machine (\blackcircled{2}), and it schedules syndrome rounds and decodes for waiting processes (\blackcircled{3}). The scheduler dispatches a call when the resource accounts, at the right of the figure, grant its sites and capacity, and a server executes the call. \S\ref{sec:model} states the kernel as an abstract model.

\paragraph{Interface.}
\label{sec:interface}
Each need of a fault-tolerant program is a system call (requirement~\blackcircled{1}, Figure~\ref{fig:calls}): fresh ancillas, routes, magic states, decoding, Pauli-frame updates, and the logical readout, which returns a code block's logical bit after the Pauli frame has corrected it. A QSysASM statement names an instruction or system call, its qubits, the records it reads or writes, and an optional guard. The kernel schedules both kinds of statement as jobs, and they differ in what they use. A gate or a measurement acts on qubits that its process already holds: it needs a gate slot, for a duration that the machine declares. A system call asks for a resource that processes share. The kernel grants it from the machine's capacity and a server performs it, so its latency depends on the other processes, and a magic-state request can be rejected and issued again.

\paragraph{Architecture.}
We design \sys{} as a microkernel to make verification easier. We follow Liedtke's criterion of minimality: a concept stays inside only if moving it outside ``would prevent the implementation of the system's required functionality''~\cite{liedtke1995microkernel}. In \sys{} the required functionality includes a time bound under contention. Two servers could each grant the same last free slot. The kernel therefore grants shared sites and capacity, and the allocator chooses the individual sites. The system enforces no protection boundary around the servers. Servers implement the services (green in Figure~\ref{fig:kernel}): they run the decoder and the factory's circuit, handle routing, track the Pauli frame and issue the control pulses of gates. The kernel sees each request as a \emph{job} with a duration and a resource demand: a \call{route} is the same job whether a coupler, a shuttle or a tweezer carries it out (Figure~\ref{fig:calls}). So the kernel is identical on every machine (requirement~\blackcircled{2}). Each QPU has its own \emph{lowering} to assembly (\S\ref{sec:system}) and its own \emph{machine declaration}, which gives each job its duration and demand.
Requirement~\blackcircled{3} decides the four things the kernel models. A \emph{process} is a program with its allocated code blocks. The seven calls are requests of the program; the rounds and decoding of its code blocks are work that no call requests (Figure~\ref{fig:processes}). \emph{Memory} is the qubit sites, the locations of physical qubits: a process gets a quota of sites at admission and keeps it until it ends. Quotas are our choice: first-come grants can deadlock (\S\ref{sec:eval-processes}). A \emph{service} is any other resource that jobs share: gate slots, routes, ancilla preparation, decoders, factories, classical links and the kernel's processor. Each has a capacity, and no job starts beyond it. A \emph{reservation} sets capacity aside for one process. Only that process's own program can then delay the round of its code block (\S\ref{sec:ft}). Mechanism is separate from policy~\cite{levin1975hydra}: the rules fix what is legal and what is reserved, and a policy only orders legal events (\S\ref{sec:order}).

\subsection{Abstract model in \sys{} Kernel}
\label{sec:model}
A code block's deadline keeps approaching while its process waits, in every run, so no test can establish requirement~\blackcircled{3}. We therefore define the kernel again, as an abstract model: a state, timed events, and rules that say which event may follow a state. A guarantee is a property of every event sequence the rules allow, and \S\ref{sec:verification} relates the kernel's C code to them. Our running example is Figure~\ref{fig:processes}: process A applies a $T$ gate and process B holds a memory, on 110 sites.

\emph{Inputs.} Its inputs are each job's duration and demand and each service's capacity. Calibration raises a duration until the run of the lowered call fits its window (\S\ref{sec:calibration}), for that run only. No input contains the time a call waits: it follows from the rules, when the capacity it needs is in use.

\emph{Machine and workload.} A machine $M=\langle N,(C_j)_{j\in\mathcal S}\rangle$ has $N$ qubit sites and a capacity $C_j$ of each shared service $j$. In our running example (Figure~\ref{fig:processes}) $N=110$, with one decoder and one factory. A program $P=\langle q,(\sigma_i)_i\rangle$ has a quota $q$, the most sites it may hold. Its statement $\sigma_i=\langle\mathrm{pre}_i,\mathbf w_i,x_i^{+},x_i^{-},\ell_i\rangle$ depends on earlier statements $\mathrm{pre}_i$, holds $w_{ij}$ units of service $j$ for its duration $\ell_i$, and takes $x_i^{+}$ and returns $x_i^{-}$ sites. A manifest $F$ declares its code blocks and sections (\S\ref{sec:process-def}). The inputs $I$ record the outcomes that only a run decides: skipped statements, rejected factory attempts and a cancellation. They also record what the process requests: a timeout, a number of attempts, a fault-tolerant deadline $g$ and a reservation (\S\ref{sec:ft}). A workload of $k$ processes is $\Gamma=(M,(P_p,F_p,I_p)_{p<k})$.

\emph{State.} The kernel's state is the gray part of Figure~\ref{fig:kernel}:
\begin{equation}
 s=\langle\, t,\ Q_{\mathrm{adm}},\ \mathcal J,\ (\pi_p,h_p)_{p<k},\ (\beta_b)_b,\ \Lambda\,\rangle .
 \label{eq:state}
\end{equation}
$t$ is the current time, $Q_{\mathrm{adm}}$ the admission queue, and $\mathcal J$ the set of jobs in progress, each with its end time and demand. $\pi_p$ records the status of process $p$ and which of its statements have started and finished, and $h_p$ the number of sites it holds. $\beta_b$ records whether code block $b$ is allocated or retired, and whether it is in a syndrome round or held by a section. It also stores the number $u_b$ of undecoded rounds and the end time $\mathsf{lastEnd}(b)$ of its last round or section. $\Lambda_j$ is the maintenance load of the resident processes' code blocks on service $j$ (Eq.~\ref{eq:load}). Three invariants hold in every reachable state:
\begin{equation}
\begin{array}{@{}l@{\quad}l@{}}
\text{qubit memory} & h_p\le q_p,\qquad \sum_{p\ \mathrm{resident}} q_p\le N\\[1pt]
\text{services} & \mathsf{used}_j(s)=\sum_{y\in\mathcal J} w_{yj}\ \le\ C_j\\[1pt]
\text{decoding} & u_b\le U_b
\end{array}
\label{eq:inv}
\end{equation}
$U_b$ is the capacity of the code block's buffer of undecoded syndrome rounds, the real-time classical memory.
\emph{Maintenance contract and fault-tolerant deadline.} Two inputs say what fault tolerance asks of the kernel. They are the core of the model. The \emph{fault-tolerance maintenance contract} $\kappa_b=\langle R_b,\mathbf r_b,D_b,\mathbf d_b,B_b,U_b\rangle$ of a code block $b$ prices its upkeep. A syndrome round lasts $R_b$ and holds $r_{bj}$ units of each service $j$. One run of the decoder, a \emph{decode}, covers at most $B_b$ rounds, lasts $D_b$ and holds $d_{bj}$. At most $U_b$ rounds may await decoding. The \emph{fault-tolerant deadline} $g$ of a process is the longest time that one of its allocated code blocks may go without a syndrome round. For A's data block in the example, $R_b=5.05$\,\us{}, $D_b=1.03$\,\us{}, $B_b=1$ and $U_b=4$. The deadline is a guard on events, not an invariant:
\begin{equation}
 s\xrightarrow{\langle t_e,p,\alpha\rangle}s' \ \ \text{requires}\ \ \neg\mathsf{missed}(s,p,t_e)\ \lor\ \alpha\in\{\mathsf{fail},\mathsf{cancel}\}.
 \label{eq:guard}
\end{equation}
$\mathsf{missed}(s,p,t)$ holds when $p$ is resident, unfinished and not draining, and one of its allocated code blocks $b$ has no round in progress and $\mathsf{lastEnd}(b)+g<t$. So once a code block has waited longer than $g$ for its next syndrome round, the kernel may only fail or cancel its process. In the example $g$ is one round time, 5.05\,\us{}.

\emph{Events and rules.} An event $e=\langle t_e,p,\alpha\rangle$ is an action $\alpha$ of the kernel for process $p$ at time $t_e$. A rule is a partial function $\mathsf{step}_\Gamma$. We write $s\xrightarrow{e}_{\Gamma}s'$ for one step and $s\overset{\tau}{\Longrightarrow}_{\Gamma}s'$ for a finite sequence $\tau$ of events, a \emph{timed trace}. A trace is \emph{legal} when it can be taken from the empty machine $s_0$, and the \emph{behavior} $[\![\Gamma]\!]_{i}$ of a workload at layer $i$ is its set of legal traces. For example, the trace of Figure~\ref{fig:processes} begins $\langle 0,\mathrm A,\mathsf{submit}\rangle$, $\langle 0,\mathrm A,\mathsf{admit}\rangle$, \ldots, $\langle 160,\mathrm A,\mathsf{round}\,b\rangle$, \ldots, $\langle 5212,\mathrm A,\mathsf{roundEnd}\,b\rangle$, $\langle 5212,\mathrm A,\mathsf{decode}\,b\rangle$: A is submitted and admitted at time 0, the kernel starts a syndrome round on A's data block $b$ at 160\,ns, and when that round ends at 5,212\,ns it starts the decode. A rule says when an event may happen. The rules form six layers, each adding events or guards to the one below:
\begin{equation}
\begin{array}{@{}l@{\ }l@{}}
\mathcal L_0\ \text{core} & \mathsf{submit},\mathsf{admit},\mathsf{refuse},\mathsf{init},\mathsf{start}\,i,\mathsf{finish}\,i,\mathsf{exit}\\
\mathcal L_1\ \text{code blocks} & +\mathsf{round}/\mathsf{roundEnd}\,b,\,\mathsf{decode}/\mathsf{decodeEnd}\,b\\
\mathcal L_2\ \text{run time} & +\ \mathsf{skip}\,i,\ \mathsf{reject}\,i,\ \mathsf{cancel},\ \mathsf{fail},\ \mathsf{end}\\
\mathcal L_{3\text{--}5} & \text{guards: slots, budgets, claims; } +\ \mathsf{claim}\,c
\end{array}
\label{eq:layers}
\end{equation}
Read from the bottom, $\mathcal L_0$ runs programs, $\mathcal L_1$ adds the kernel's upkeep of code blocks, $\mathcal L_2$ adds what only a run decides, such as a rejected magic state, and $\mathcal L_3$ to $\mathcal L_5$ add reservations. A rejected magic-state request is issued again. A cancelled or failed process is \emph{draining}: it finishes its jobs in progress, returns its sites and ends.

\section{Fault-tolerant quantum processes}
\label{sec:processes}
We define a process and three kernel decisions for it: what it is owed (\S\ref{sec:process-def}), when it is admitted (\S\ref{sec:admission}), and which legal event comes next (\S\ref{sec:order}). The key idea: \emph{maintenance belongs to the kernel}: no program contains a syndrome round, so the kernel knows a code block's recurring work before admission. Figure~\ref{fig:processes} is our running example. It has two processes: A waits for a magic state and applies a $T$ gate, B is a logical memory, and neither program contains a syndrome round. The figure draws the kernel's timetable on a transmon machine, in \us{}, with B arriving at 2.5\,\us{}, and the same run as a timed trace $\tau$ of \exEvents{} events, one mark per event. The bottom lines give the symbols of \S\ref{sec:model} and \S\ref{sec:process-def} their values in this run.
\subsection{Process model and submission}
\label{sec:process-def}
A \emph{fault-tolerant quantum process} is a submitted program with the state the kernel keeps for it: $\pi_p$, $h_p$ and the records $\beta_b$ of its code blocks (Eq.~\ref{eq:state}). \sys{} follows three rules. An admitted process keeps its qubit sites: the kernel never swaps an encoded state out to make room. The kernel owes every allocated code block a syndrome round within its fault-tolerant deadline, and a decode before its buffer fills. A process that misses its deadline is ended with an error, because an unknown quantum state has no backup copy to restart from.

A submission is a flat QSysASM program without times and a \emph{manifest} $F=\langle(\kappa_b)_b,(S_c)_c\rangle$ of its code blocks and \emph{sections}. A section $S_c$ is a range of statements that the compiler marks as one logical operation, such as a transversal CNOT. While a section is open, the kernel starts no round on its code blocks.
The maintenance contract $\kappa_b$ (\S\ref{sec:model}) says what the kernel owes code block $b$. The rules of $\mathcal L_1$ state the protocol:
\begin{equation}
\begin{array}{@{}l@{\ \ }l@{}}
s\xrightarrow{\mathsf{round}\,b}s' & \text{if $b$ is allocated, in no round or section, }u_b{<}U_b\\[1pt]
s\xrightarrow{\mathsf{decode}\,b}s' & \text{if } u_b>0 \text{ and no decode of $b$ is in progress}
\end{array}
\label{eq:maint}
\end{equation}
and both need free capacity in every service they use. The guard $u_b<U_b$ keeps the third invariant of Eq.~\ref{eq:inv}. The kernel measures $R$, $\mathbf r$, $D$ and $\mathbf d$ by scheduling one round and one decode alone on the declared machine. The fault-tolerant deadline is a separate input. A process requests $g$. The machine declares $\Delta$, the longest real time an allocated code block may go without a syndrome round (\S\ref{sec:ft}). Our experiments use $B_b=1$, $U_b=4$ and a deadline of one round.

\subsection{Admission}
\label{sec:admission}
Admitting a process commits the kernel to the syndrome rounds and decoding of its code blocks until it ends, whether it runs or waits. The kernel therefore decides before anything is installed, in three steps. First, the kernel \emph{refuses} a process that could not run even alone on this machine: its quota, a job's demand or the maintenance of its code blocks exceeds the machine's resources. Its default \emph{quota} $q_p$ is the peak number of sites it holds when its statements run one after another. Second, the kernel checks that the new quota fits beside the quotas of the resident processes (Eq.~\ref{eq:inv}), and that the combined maintenance load fits the capacity of every service $j$:
\begin{equation}
  \Lambda_j=\sum_{b}\Bigl(r_{bj} + d_{bj}\,\frac{D_b}{B_b R_b}\Bigr) \le C_j ,
  \label{eq:load}
\end{equation}
where $b$ ranges over the code blocks of the resident processes and of the newcomer. The upkeep already promised, plus the newcomer's, must fit every service. Both terms load service $j$: what the rounds of $b$ hold when they run back to back, and the fraction of time its decodes hold. A process that passes both tests is \emph{admitted} and stays \emph{resident} until it ends. Otherwise it stays \emph{queued}, in order of arrival or priority, and no smaller process overtakes the head of the queue. Third, an admitted process \emph{reserves} capacity or runs without a reservation (\S\ref{sec:ft}).

Here $q_{\mathrm A}=34$ and $q_{\mathrm B}=17$ fit $N=110$ sites. The three code blocks load the decoder to $\Lambda_{\mathrm{dec}}=3\times 1.03/5.05=0.61\le C_{\mathrm{dec}}=1$. The kernel admits both on arrival, unreserved.

\subsection{Scheduling}
\label{sec:order}
\label{sec:ordered-progress}
Most earlier work schedules at compile time: a compiler plans the routes and ancillas of one program that owns its machine~\cite{beverland2022edge,watkins2024high,zac2025}. On a shared machine three inputs are unknown at compile time: when other programs arrive, how many attempts a magic state takes, and which guarded statements are skipped. \sys{} therefore keeps the compiler's order within a program, its dependencies $\mathrm{pre}_i$, and schedules across programs when these inputs are known. The compile-time approach gives each program the machine to itself, which is the exclusive use that \S\ref{sec:eval-processes} compares against.

The rules say which events are legal, and a scheduler chooses among them. Our scheduler is Algorithm~\ref{alg:kernel}, a function $K$. Its inputs are a workload $\Gamma$ and an event \emph{budget} $n$. It returns $K(\Gamma,n)=(\tau_n,s_n)$: a trace of at most $n$ events and the state they reach. The \emph{timetable} $T(\tau_n)$ has one entry for each statement that starts: its qubits and its time window, from its start for its duration. At the current time the scheduler takes the first step that the rules allow, in a fixed \emph{priority order}, and otherwise advances time.

\begin{algorithm}[t]
\caption{The scheduler $K$: steps in priority order}
\label{alg:kernel}
\begin{algorithmic}[1]
\Loop
  \If{$n$ events were taken} \Return
  \ElsIf{a job ends} give back all it held
  \ElsIf{a program has arrived} queue it
  \ElsIf{a process can be admitted, refused or ended} do so
  \ElsIf{a ready statement \emph{may start}} start the oldest, after its section has claimed its code blocks
  \ElsIf{a decode or round \emph{may start}} start it, the code block served least recently first
  \ElsIf{an end, arrival or limit lies ahead} move time to it
  \Else{} \Return
  \EndIf
\EndLoop
\Statex A job of process $p$ that holds $\mathbf w$ and takes $x^{+}$ sites \emph{may start} when (i) $\mathsf{used}_j(s)+w_j\le C_j$ for every $j$, (ii) $h_p+x^{+}\le q_p$, (iii) every earlier site request of $p$ has started, and (iv) the code blocks of a section it opens are ready.
\end{algorithmic}
\end{algorithm}

\begin{figure}[t]
\centering
\resizebox{\columnwidth}{!}{\input{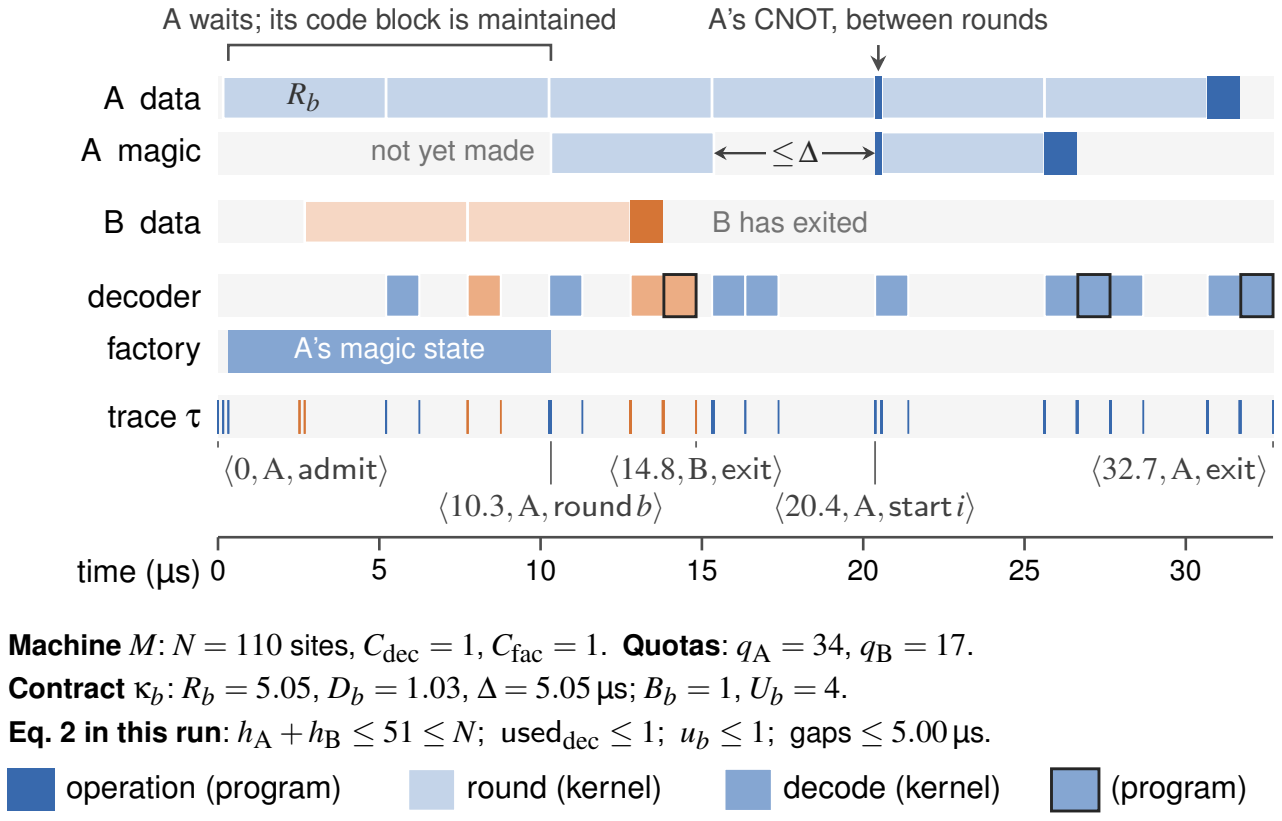}}
\caption{The running example.}
\label{fig:processes}
\end{figure}

\paragraph{Schedule of the running example.}
Follow A in Figure~\ref{fig:processes}. The kernel starts rounds and decodes only when no statement can start (line~7), so they fill the time the program leaves. While A waits 10\,\us{} for its magic state, the kernel runs two syndrome rounds on A's data code block and decodes each. The longest gap between rounds of a code block is 5.00\,\us{}, within $\Delta=5.05$\,\us{}. This is an observation: neither process holds a reservation, and the bound of Theorem~\ref{thm:ft} requires one.

\paragraph{Scheduling policies.}
Algorithm~\ref{alg:kernel} is a fixed mechanism with three classical policies: first in, first out for the admission queue, first come, first served among ready statements (line~6), and round robin over code blocks for the kernel's own maintenance (line~7). The dispatch order is a parameter $\pi$ of the scheduler, $K_\pi$. Theorems~\ref{thm:starve} and~\ref{thm:ft} are proved for every $\pi$ (\S\ref{sec:ft}). The refinement of the C code is proved for the default order and tested for an alternative. The maintenance order is fixed, because Theorem~\ref{thm:starve} uses the fairness of round robin. Finding the best timetable is strongly NP-hard~\cite{garey1979computers}, and our scheduler is a list-scheduling heuristic~\cite{graham1969bounds}.
\section{Verification}
\label{sec:verification}
While one process uses a factory, another may need a syndrome round before its logical data can be damaged. Can it still get that round in time? We answer three questions. Which trace does the C kernel emit (\S\ref{sec:proof-stack})? What do the rules permit, and does the scheduler terminate (\S\ref{sec:classes})? When are syndrome rounds on time (\S\ref{sec:ft})? \S\ref{sec:asm} then goes down to each QPU's assembly. Each property is proved once in Lean~\cite{moura2021lean4}, at the most abstract layer that states it (Figure~\ref{fig:proofstack}).

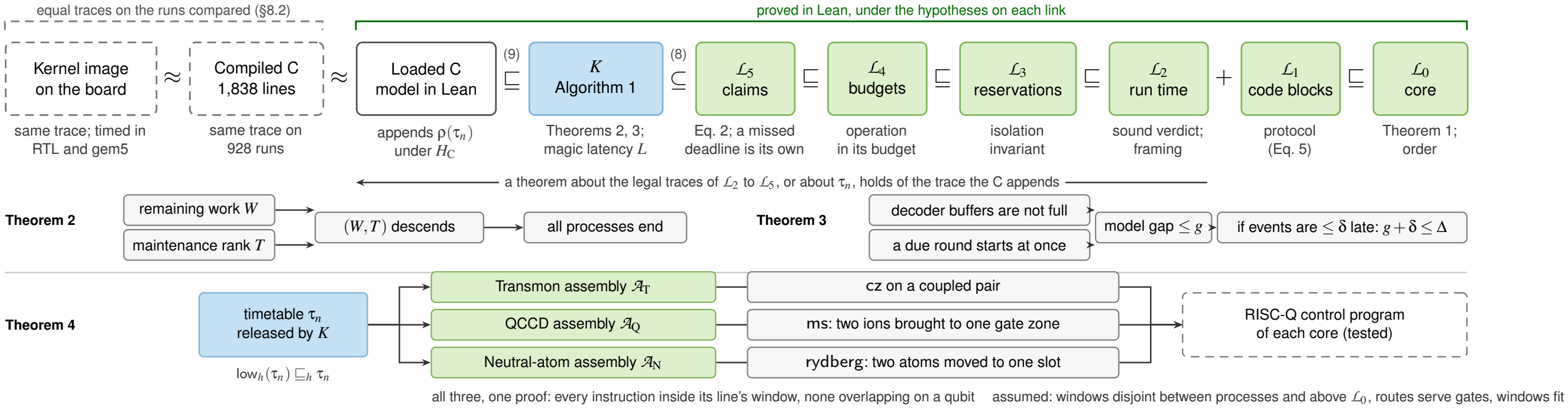
\begin{figure*}[t]
\centering
\resizebox{\textwidth}{!}{\definecolor{rsRule}{HTML}{DDF0CC}\definecolor{rsRuleLine}{HTML}{7FB45A}
\definecolor{rsSpec}{HTML}{C3E0F4}\definecolor{rsSpecLine}{HTML}{7FB2D6}
\colorlet{rsProved}{green!42!black}
\begin{tikzpicture}[x=1pt,y=1pt,font=\sffamily\fontsize{6.2}{7.1}\selectfont,
  bx/.style={draw=black!70,fill=white,rounded corners=2pt,line width=.55pt,inner sep=0pt,minimum height=25pt,align=center,anchor=north west},
  rule/.style={bx,draw=rsRuleLine,fill=rsRule},
  spec/.style={bx,draw=rsSpecLine,fill=rsSpec},
  built/.style={bx,densely dashed,draw=black!55},
  rel/.style={inner sep=0pt,font=\fontsize{8}{9}\selectfont},
  eqn/.style={inner sep=0pt,font=\sffamily\fontsize{5.3}{6}\selectfont,text=black!70},
  prop/.style={inner sep=0pt,align=center,anchor=north,font=\sffamily\fontsize{5.6}{6.3}\selectfont,text=black!78},
  mini/.style={draw=black!50,fill=black!3,rounded corners=1.5pt,line width=.45pt,inner sep=0pt,minimum height=10.5pt,align=center,font=\sffamily\fontsize{5.7}{6.4}\selectfont},
  to/.style={-{Stealth[length=3pt,width=2.4pt]},draw=black!80,line width=.5pt}]

\draw[draw=black!50,densely dashed,line width=.6pt] (0,-4) -- (0,-1) -- (109.5,-1) -- (109.5,-4);
\node[eqn,anchor=south,text=black!70] at (54.75,0) {equal traces on the runs compared (\S\ref{sec:eval-guarantees})};
\draw[draw=rsProved,line width=.6pt] (121,-4) -- (121,-1) -- (504,-1) -- (504,-4);
\node[eqn,anchor=south,text=rsProved] at (312.5,0) {proved in Lean, under the hypotheses on each link};

\node[built,minimum width=52pt] (hw) at (0,-8) {Kernel image\\on the board};
\node[built,minimum width=46pt] (cc) at (63.5,-8) {Compiled C\\\vKernelLoc{} lines};
\node[bx,minimum width=48pt] (cm) at (121,-8) {Loaded C\\model in Lean};
\node[spec,minimum width=46pt] (kk) at (180.5,-8) {$K$\\Algorithm~\ref{alg:kernel}};
\node[rule,minimum width=34pt] (l5) at (238,-8) {$\mathcal L_5$\\claims};
\node[rule,minimum width=34pt] (l4) at (283.5,-8) {$\mathcal L_4$\\budgets};
\node[rule,minimum width=40pt] (l3) at (329,-8) {$\mathcal L_3$\\reservations};
\node[rule,minimum width=34pt] (l2) at (380.5,-8) {$\mathcal L_2$\\run time};
\node[rule,minimum width=34pt] (l1) at (426,-8) {$\mathcal L_1$\\code blocks};
\node[rule,minimum width=32.5pt] (l0) at (471.5,-8) {$\mathcal L_0$\\core};

\node[rel] at (57.75,-20.5) {$\approx$};
\node[rel] at (115.25,-20.5) {$\approx$};
\node[rel] at (174.75,-21.5) {$\sqsubseteq$};\node[eqn] at (174.75,-12.5) {(\ref{eq:fq-refine})};
\node[rel] at (232.25,-21.5) {$\subseteq$};\node[eqn] at (232.25,-12.5) {(\ref{eq:fq-rules})};
\node[rel] at (277.75,-20.5) {$\sqsubseteq$};
\node[rel] at (323.25,-20.5) {$\sqsubseteq$};
\node[rel] at (374.75,-20.5) {$\sqsubseteq$};
\node[rel] at (420.25,-20.5) {$+$};
\node[rel] at (465.75,-20.5) {$\sqsubseteq$};

\node[prop] at (26,-36.5) {same trace; timed in\\RTL and gem5};
\node[prop] at (86.5,-36.5) {same trace on\\\vSameLog{} runs};
\node[prop] at (145,-36.5) {appends $\rho(\tau_n)$\\under $H_{\mathrm C}$};
\node[prop] at (203.5,-36.5) {Theorems~\ref{thm:starve}, \ref{thm:ft};\\magic latency $L$};
\node[prop] at (255,-36.5) {Eq.~\ref{eq:inv}; a missed\\deadline is its own};
\node[prop] at (300.5,-36.5) {operation\\in its budget};
\node[prop] at (349,-36.5) {isolation\\invariant};
\node[prop] at (397.5,-36.5) {sound verdict;\\framing};
\node[prop] at (443,-36.5) {protocol\\(Eq.~\ref{eq:maint})};
\node[prop] at (487.75,-36.5) {Theorem~\ref{thm:progress};\\order};

\draw[to] (414.5,-56.5) -- (121,-56.5);
\node[eqn,fill=white,inner sep=2pt,text=black!80] at (268,-56.5) {a theorem about the legal traces of $\mathcal L_2$ to $\mathcal L_5$, or about $\tau_n$, holds of the trace the C appends};

\node[eqn,anchor=west,text=black] at (0,-69.5) {\textbf{Theorem~\ref{thm:starve}}};
\node[mini,minimum width=52pt] (w) at (67,-66) {remaining work $W$};
\node[mini,minimum width=52pt] (t) at (67,-78) {maintenance rank $T$};
\node[mini,minimum width=58pt] (lex) at (136,-72) {$(W,T)$ descends};
\node[mini,minimum width=56pt] (end) at (207,-72) {all processes end};
\draw[to] (w.east) -- (lex.west |- w.east);
\draw[to] (t.east) -- (lex.west |- t.east);
\draw[to] (lex.east) -- (end.west);
\node[eqn,anchor=west,text=black] at (259,-69.5) {\textbf{Theorem~\ref{thm:ft}}};
\node[mini,minimum width=76pt] (buf) at (336,-66) {decoder buffers are not full};
\node[mini,minimum width=76pt] (ref) at (336,-78) {a due round starts at once};
\node[mini,minimum width=40pt] (gap) at (396,-72) {model gap $\le g$};
\node[mini,minimum width=86pt] (dl) at (461,-72) {if events are $\le\delta$ late: $g+\delta\le\Delta$};
\draw[to] (buf.east) -- (gap.west |- buf.east);
\draw[to] (ref.east) -- (gap.west |- ref.east);
\draw[to] (gap.east) -- (dl.west);
\draw[draw=black!25,line width=.4pt] (0,-87.5) -- (504,-87.5);
\node[eqn,anchor=west,text=black] at (0,-105.5) {\textbf{Theorem~\ref{thm:asm}}};
\node[mini,draw=rsSpecLine,fill=rsSpec,minimum width=58pt,minimum height=22pt] (tt) at (96,-105.5) {timetable $\tau_n$\\released by $K$};
\foreach \k/\y/\name/\what in {
    t/-92.5/{Transmon assembly $\mathcal A_{\mathrm T}$}/{$\mathsf{cz}$ on a coupled pair},
    q/-105.5/{QCCD assembly $\mathcal A_{\mathrm Q}$}/{$\mathsf{ms}$: two ions brought to one gate zone},
    n/-118.5/{Neutral-atom assembly $\mathcal A_{\mathrm N}$}/{$\mathsf{rydberg}$: two atoms moved to one slot}}{
  \node[mini,draw=rsRuleLine,fill=rsRule,minimum width=98pt] (a\k) at (196,\y) {\name};
  \node[mini,minimum width=128pt] (w\k) at (320,\y) {\what};
  \draw[to] (tt.east) -- (136,-105.5) |- (a\k.west);
  \draw[draw=black!80,line width=.5pt] (a\k.east) -- (w\k.west);
  \draw[to] (w\k.east) -- (395,\y) -- (395,-105.5) -- (406,-105.5);}
\node[eqn,text=black!80] at (96,-122.5) {$\mathsf{low}_h(\tau_n)\sqsubseteq_h\tau_n$};
\node[mini,densely dashed,draw=black!55,fill=white,minimum width=98pt,minimum height=22pt] at (455,-105.5) {RISC-Q control program\\of each core (tested)};
\node[eqn,anchor=west,text=black!80] at (147,-130.5) {all three, one proof: every instruction inside its line's window, none overlapping on a qubit \quad assumed: windows disjoint between processes and above $\mathcal L_0$, routes serve gates, windows fit};
\end{tikzpicture}}
\caption{The specification stack and its refinement.}
\label{fig:proofstack}
\end{figure*}

\subsection{Specification stack and refinement}
\label{sec:proof-stack}
The specification is the six rule layers of \S\ref{sec:model}, green in Figure~\ref{fig:proofstack}. Below them is the scheduler $K$ of Algorithm~\ref{alg:kernel}, a Lean function, in blue. Below $K$ is the kernel's C code, which we import into a Lean model of its C subset. A $\sqsubseteq$ between rule layers is Eq.~\ref{eq:fq-layers}, and the first $\sqsubseteq$ is Eq.~\ref{eq:fq-refine}. Where the figure writes $+$, no inclusion is stated, and the invariants are proved again on $\mathcal L_5$. Dashed parts are compared on runs, not proved. The lower part of the figure lists the lemmas used by Theorems~\ref{thm:starve} and~\ref{thm:ft}, and the fork below the timetable into three assemblies (Theorem~\ref{thm:asm}).

\emph{Between rule layers.} Write $\lfloor\tau\rfloor_4$ for a trace of $\mathcal L_5$ with its claim events erased, and $\lfloor\tau\rfloor_0$ for a trace of $\mathcal L_1$ with the kernel's own rounds and decodes erased. Lean proves by forward simulation
\begin{equation}
 \lfloor[\![\Gamma]\!]_{5}\rfloor_4\subseteq[\![\Gamma]\!]_{4}\subseteq[\![\Gamma]\!]_{3}\subseteq[\![\Gamma]\!]_{2},
 \quad \lfloor[\![\Gamma]\!]_{1}\rfloor_0\subseteq[\![\Gamma]\!]_{0}.
 \label{eq:fq-layers}
\end{equation}
An inclusion transfers a property of \emph{every} legal trace of its right side to the erased traces of its left side.
\emph{The scheduler and the C.} Let $(\tau_n,s_n)=K(\Gamma,n)$. Write $O(m)$ for the public event trace stored in C memory $m$, and $\rho$ for the encoding of specification events in that format. Two facts tie the stack together:
\begin{align}
 &s_0\overset{\tau_n}{\Longrightarrow}_{\Gamma}s_n \ \text{ in } \mathcal L_5,
      \label{eq:fq-rules}\\
 H_{\mathrm C}(\Gamma,m,n) \ \Longrightarrow\quad
 &\exists m'.\;m\Downarrow_{\Gamma,n}m'
 \ \land\ O(m')=O(m)\cdot\rho(\tau_n).
      \label{eq:fq-refine}
\end{align}
Equation~\eqref{eq:fq-rules} says that the scheduler's trace is legal, for every budget. For Equation~\eqref{eq:fq-refine}, the loader writes $\Gamma$ into a memory $m$. Under $H_{\mathrm C}$, the modeled C calls that prepare and schedule the workload then return ($\Downarrow$) and append exactly $\rho(\tau_n)$ to the public trace. This is an equality on that one observation. Its four premises $H_{\mathrm C}$ (input bounds, the loader's memory layout, the run bound, fixed-width time arithmetic) each have a checker that is proved sound. The trace is timed, so the equality also covers when each event happens, in the model.

\emph{Scope and trust.} The theorems quantify over finite workloads: a batch $\Gamma$ and a budget $n$. For one process, the other processes and the outcomes in $I$ are arbitrary within each theorem's hypotheses. The C theorem takes the whole batch at once and omits the allocator of sites. We trust the importer, the C semantics and the compiler. We test three correspondences on runs, without proof (\S\ref{sec:eval-guarantees}): the compiled scheduler against $K$, the online front end against the kernel on a whole batch, and the control-core image against RTL simulation.

\subsection{Invariants, progress and no starvation}
\label{sec:classes}
The rules maintain three invariants and one order. Every state that $\mathcal L_5$ reaches satisfies Eq.~\ref{eq:inv}, with the kernel's own rounds and decodes counted among the jobs. In $\mathcal L_0$, a statement starts after its predecessors finish, statements on a qubit run in program order, and each runs once for its declared duration.

\begin{theorem}[Progress of the core rules]\label{thm:progress}
Let $s$ be reachable in $\mathcal L_0$, and write $\mathsf{open}(s)$ if some process has neither exited nor been refused. Then
\[
   \mathsf{open}(s)\ \Longrightarrow\ \exists e,s'.\ s\xrightarrow{e}_{\Gamma}s' \ \text{ in } \mathcal L_0.
\]
Moreover, every legal trace of $\mathcal L_0$ has a continuation ending in a state where each process has exited or been refused.
\end{theorem}

Put plainly, while some process is unfinished the core rules always allow a next event, and every run can be continued to the end. This rules out a stuck state of the core rules, which arises when sites are granted first come, first served.

\begin{theorem}[No starvation for a finite workload]\label{thm:starve}
Let $H_{\rm end}(\Gamma)$ require four things. Each program has a well-formed manifest and matching inputs. Each code block has one origin: admission or a single allocating statement. No skipped statement takes or returns sites or allocates a code block. Every process reserves (\S\ref{sec:ft}). Then
\[
 H_{\rm end}(\Gamma)\ \Longrightarrow\
 \exists n.\ |\tau_n|<n\ \land\ \forall p<k.\ \mathsf{ended}(s_n,p).
\]
\end{theorem}

When every process reserves, then, the scheduler finishes the whole workload: some budget lets $K$ stop with every process ended, that is exited, refused, cancelled or failed. It promises neither success nor a time bound, nor anything about unbounded arrivals.

\subsection{Fault tolerance}
\label{sec:ft}
A syndrome round protects a code block only for a while, and the \emph{fault-tolerant deadline} $g$ (\S\ref{sec:model}) is the longest it may go without one while its process waits. The reason is physical. Between rounds the qubits idle and accumulate errors, so the longer a schedule makes a code block wait, the worse its logical error rate (Figure~\ref{fig:teaser}(b)). We state the deadline in the model, show that the kernel's verdict on it is sound, and prove that a process with a reservation never misses it. The key idea is that a reservation removes every other process from the argument, so the deadline becomes an admission check on the process's own program. After a round of a code block ends, the next must start within $g$ on the model's clock, and within $\Delta\ge g+\delta$ on a machine whose events are at most $\delta$ late.

\paragraph{Fault-tolerant deadline and verdict.}
The kernel does not model noise: the deadline $g$ is its interface to a noise model. A proved bound on the wait caps the idle error that a schedule can add, and \S\ref{sec:eval-ler} simulates this cap on three platforms. A missed deadline is a violation of service, and the proofs derive no logical error rate from it. The deadline's clock of a code block starts at $\mathsf{lastEnd}(b)$: when the code block is allocated, when one of its syndrome rounds ends, and when a section releases it. By the guard of Eq.~\ref{eq:guard}, a process that has missed its deadline can only fail or be cancelled, and then it drains. Two theorems hold for every legal trace of $\mathcal L_2$, whichever scheduler produced it. \emph{No false pass}: a process that exits had not missed at any moment of its stay. \emph{No false failure}: if a process has neither a timeout nor an attempt limit, its failure implies that it had missed at that event.
\paragraph{Reservation.}
Under the priority order alone, a busy neighbor can delay a round. A process that \emph{reserves} holds a slot for the round and the decode of each of its code blocks, and a \emph{section budget}: the capacity that a section's statements may hold. Reserved capacity counts against $C_j$ even while its holder is idle, $\mathsf{used}_j+\mathsf{reserved}_j\le C_j$ ($\mathcal L_3$, $\mathcal L_4$), so no other process's job stands in the way of its round. The process's own section can still delay its round. In $\mathcal L_5$ a section \emph{claims} its code blocks before it opens, and the kernel starts no round on a claimed code block. Admission bounds that delay too. The work of each section, with one attempt of each statement and its longest round, must fit in the deadline, $\mathsf{work}(S_c)+R_b\le g$, and magic states are requested outside sections. A reservation may not fit beside those already admitted, or a section may be too long. In either case the kernel admits the process without a reservation, on unreserved capacity only and with no guarantee. A neighbor that holds the decoder interferes too: a full buffer stops a round. So each code block of a reserving process gets a decode slot. An admission test of its round, batch, transit time, decode time and buffer checks that decoding keeps up.

\begin{theorem}[Fault-tolerant deadline]\label{thm:ft}
Fix a process $p$ whose inputs declare a fault-tolerant deadline $g$. Let $H_{\rm wl}(\Gamma)$ require of the workload one origin per code block, contiguous section ranges, and the decoder admission test. Let $H_{\rm p}(\Gamma,p,g)$ require that $p$ reserves, passes the admission checks above for $g$, and that only its factory attempts can be rejected. For every budget $n$ and every factorization $\tau_n=\tau'\,e\,\tau''$,
\[
 \left.\begin{aligned}
 H_{\rm wl}(\Gamma)\ \land\ H_{\rm p}(\Gamma,p,g)\\[-2pt]
 s_0\overset{\tau'}{\Longrightarrow}_{\Gamma}s
 \end{aligned}\ \right\}
 \ \Longrightarrow\ \neg\mathsf{missed}(s,p,t_e).
\]
\end{theorem}

Put plainly, a process that reserves never has a code block wait longer than $g$ for its next syndrome round, whatever the other processes do. Here $s$ is the state just before $e$, and $e$ may be an event of any process: $p$ has not missed at any event the scheduler takes. The theorem holds for every dispatch order $\pi$ (\S\ref{sec:order}): the proof uses only that the trace is legal and that time advances only when no round, decode or statement can start.

\paragraph{Instantiation on a machine.}
Theorem~\ref{thm:ft} is about the model's clock, and it checks the deadline at the scheduler's events, not at every real instant. Let $\widehat t_e$ be the time of the corresponding event on a machine, and suppose each is at most $\delta$ late: $t_e\leq\widehat t_e\leq t_e+\delta$. Lean then proves $\widehat t_e \leq \mathsf{lastEnd}_{s}(b)+g+\delta$ for each code block the predicate covers. The reference time is the model's $\mathsf{lastEnd}$. Admission therefore requires $g+\delta\leq\Delta$. The proof assumes the correspondence of events and the lateness bound $\delta$. The bound covers the kernel's decision time and the delivery of its decision to the control cores. We measure these times (\S\ref{sec:eval-where}); the measurements prove no worst case.

\paragraph{Magic-state latency.}
The clock of a magic-state request starts at $t_0$, when the request is ready and its process is prepared. Let $A>0$ be the attempts allowed, $t_a$ the longest attempt, $n_r$ the number of requests and $f>0$ the factory slots reserved for the process, and let $L=\lfloor A t_a n_r/f\rfloor + A t_a$. Assume the hypotheses of Theorem~\ref{thm:ft}, a feasible program with guarded skips only, and attempts that each end within $t_a$. Then at any time after $t_0+L$ the request has been delivered, its attempts are exhausted, or its process is draining. A magic-state request is thus settled within $L$ of being ready: in Figure~\ref{fig:teaser}(a), $L$ is \evExMagicBound{} and the state arrives after \evExMagicMeasured{}. This does not promise delivery by $L$: admission chooses $A$ so that exhaustion is unlikely, assuming independent attempts.

\subsection{Refinement to three assemblies}
\label{sec:asm}
\label{sec:below}
Below the timetable $T=T(\tau_n)$ the stack forks by kind of QPU (Figure~\ref{fig:proofstack}, bottom) into transmon, QCCD and neutral-atom assembly: $\mathcal A_{\mathrm T}$, $\mathcal A_{\mathrm Q}$ and $\mathcal A_{\mathrm N}$.

A lowering $\mathsf{low}_h$ replaces each entry of $T$ by timed instructions of $\mathcal A_h$, placed from the start of its window (Figure~\ref{fig:calls}(c)). A program $A$ of $\mathcal A_h$ \emph{refines} $T$, written $A\sqsubseteq_h T$, when (i) every instruction lies inside the window of its entry, on that entry's qubits, (ii) no two instructions that share a qubit overlap in time, and (iii) every entangling instruction is legal on the machine.
\begin{theorem}[Refinement to assembly]\label{thm:asm}
Let $H_{\rm asm}(T,h)$ require the following. Each entry names a qubit once. Entries that share a qubit have disjoint windows. Each window is at least as long as its instructions on $h$. On a trap or an array, an earlier \call{route} serves the two qubits of each two-qubit gate, with no other route on them in between. On a chip, each gated pair has a coupler. Then
\[
 H_{\rm asm}(T,h)\ \Longrightarrow\ \mathsf{low}_h(T)\sqsubseteq_h T
 \qquad\text{for } h\in\{\mathrm T,\mathrm Q,\mathrm N\}.
\]
\end{theorem}

The theorem covers each of the three kinds of machine: if the windows of a timetable are long enough and never overlap on a qubit, the assembly program that the lowering writes plays every entry inside its window. Disjoint windows are proved for the statements of one process and assumed between processes. Windows that fit are what calibration establishes (\S\ref{sec:calibration}). On every run we also check the RISC-Q control programs that actually run against the same windows.

\section{Implementation}
\label{sec:implementation}

The kernel is one C file, built for a host, as WebAssembly, and for a board's control core or its processor. The rules charge the preparation of a program's timetable as a job on the kernel's processor. The kernel computes the timetable before the run on a control core, and on transmons (\S\ref{sec:eval-where}). It takes run-time outcomes, such as a rejected attempt, as inputs.

\paragraph{Calibration.}
\label{sec:calibration}
An optimistic declared duration admits a timetable that the hardware cannot run. After a run, we raise each declared duration to the longest time that the run needed for it, rounded up to the controller's time grid. The kernel then measures its maintenance contracts and schedules again, until the run conforms. A calibrated run is no worst case for other workloads.

\section{Evaluation}
\label{sec:evaluation}
We answer three questions. Does the design system reproduce published experiments on three platforms (\S\ref{sec:eval-twin})? Do the proved bounds hold in every run, and do they bound the logical error rate (\S\ref{sec:eval-verified})? Does sharing the machine pay (\S\ref{sec:eval-processes})? Each result is read from a stored run of the artifact on the design system.

\paragraph{Benchmarks.}
\label{sec:eval-programs}
The suite has \evBenchmarks{} benchmarks on seven hardware designs of three platforms. \emph{Published experiments}: \evRepBenchmarks{} reports, two of them factories. \emph{Small programs}: \evSmallBenchmarks{} runs of 12 programs on one to six code blocks (memories, Bell and GHZ states, merges, parity checks, $T$ gates by injection), each on every design. \emph{Stress}: four processes on each of \evStressBenchmarks{} machines of \lgKernelMaxQubits{} physical qubits, with a distant factory that rejects attempts. \emph{Without the kernel}, the design system runs the timetable that an experiment or a compiler fixed. \emph{With the kernel}, the program requests a reservation (\S\ref{sec:ft}): it \emph{reserves}, on the stored machine or with capacity added ($\dagger$), is \emph{refused}, or runs \emph{best effort} without a bound.

\paragraph{Noise model.}
\label{sec:eval-noise}
The kernel's schedule enters the noise only through idle time. For each code block we read from the kernel's trace the wait $t$ between consecutive syndrome rounds. We build a rotated surface-code memory with the same rounds in Stim~\cite{gidney2021stim} and, after each round, apply to its data qubits a Pauli channel $(p_x,p_y,p_z)$ that depends on $t$. On transmons it is the Pauli twirl of amplitude damping and dephasing, with $T_1=51$\,\us{} and $T_2=50$\,\us{}~\cite{besedin2026surgery}:
\[ p_x=p_y=\tfrac14\bigl(1-e^{-t/T_1}\bigr),\qquad p_z=\tfrac12\bigl(1-e^{-t/T_2}\bigr)-p_x. \]
In words: the longer a code block waits, the more likely its data qubits flip; a wait of $t=1$\,\us{} gives $p_z\approx0.5\%$. Atoms and ions only dephase, $p_z=\tfrac12(1-e^{-t/T_2})$, with $T_2=2$\,s on atoms and 600\,s on ions; an ion chain also heats~\cite{moses2023racetrack} until it is cooled again, which raises the error of its next two-qubit gates. Gates, measurements and resets carry fixed circuit noise: SI1000~\cite{gidney2021honeycomb} at $p=10^{-3}$ on transmons, and each paper's rates on atoms and ions~\cite{sales2025distillation,luthra2026pauli}. We also report transmons with SI1000's own, slower idle rate, and ions always recooled. PyMatching~\cite{higgott2025sparse} decodes offline. Only storage error is simulated, and crosstalk between processes is not modeled. A process's failure probability is $1-\prod_b(1-p_b)$ over the LERs $p_b$ of its code blocks.

\subsection{Reproduction of published experiments}
\label{sec:eval-twin}
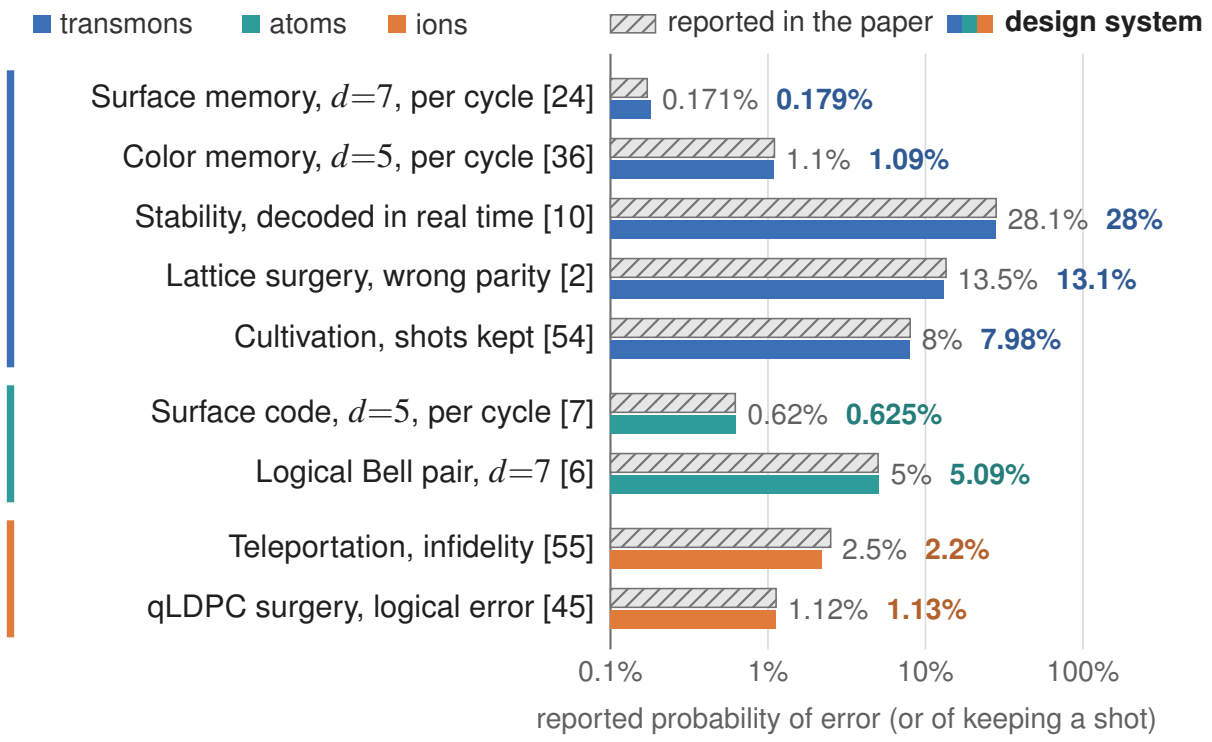
\begin{figure}[t]
\centering
\resizebox{\columnwidth}{!}{\begin{tikzpicture}[font=\sffamily\fontsize{6.5}{7.6}\selectfont,
  tiny/.style={inner sep=1pt, text=black!62, font=\sffamily\fontsize{6}{6.8}\selectfont}]
\path (0,0) (8.45,0);
\draw[gray!30, line width=0.3pt] (4.05,-3.67) -- (4.05,0.3);
\node[tiny, anchor=north, inner sep=0pt] at (4.05,-3.74) {0.1\%};
\draw[gray!30, line width=0.3pt] (5.1,-3.67) -- (5.1,0.3);
\node[tiny, anchor=north, inner sep=0pt] at (5.1,-3.74) {1\%};
\draw[gray!30, line width=0.3pt] (6.15,-3.67) -- (6.15,0.3);
\node[tiny, anchor=north, inner sep=0pt] at (6.15,-3.74) {10\%};
\draw[gray!30, line width=0.3pt] (7.2,-3.67) -- (7.2,0.3);
\node[tiny, anchor=north, inner sep=0pt] at (7.2,-3.74) {100\%};
\draw[black!55, line width=0.4pt] (4.05,-3.67) -- (4.05,0.3);
\node[tiny, anchor=north, inner sep=0pt] at (5.625,-4.05) {reported probability of error (or of keeping a shot)};
\node[anchor=east, inner sep=0pt, text=black!88] at (3.95,0) {Surface memory, $d{=}7$, per cycle~\cite{google2025below}};
\fill[black!10] (4.05,0.01) rectangle (4.295,0.135); \fill[pattern=north east lines, pattern color=black!55] (4.05,0.01) rectangle (4.295,0.135); \draw[black!55, line width=0.3pt] (4.05,0.01) rectangle (4.295,0.135);
\fill[cQubit] (4.05,-0.135) rectangle (4.317,-0.01);
\node[tiny, anchor=west, inner sep=0pt, text=black!62] (v) at (4.387,0) {0.171\%};
\node[anchor=west, inner sep=0pt, text=cQubit!80!black, font=\sffamily\bfseries\fontsize{6}{6.8}\selectfont] at ([xshift=3pt]v.east) {0.179\%};
\node[anchor=east, inner sep=0pt, text=black!88] at (3.95,-0.4) {Color memory, $d{=}5$, per cycle~\cite{lacroix2025colour}};
\fill[black!10] (4.05,-0.39) rectangle (5.143,-0.265); \fill[pattern=north east lines, pattern color=black!55] (4.05,-0.39) rectangle (5.143,-0.265); \draw[black!55, line width=0.3pt] (4.05,-0.39) rectangle (5.143,-0.265);
\fill[cQubit] (4.05,-0.535) rectangle (5.138,-0.41);
\node[tiny, anchor=west, inner sep=0pt, text=black!62] (v) at (5.213,-0.4) {1.1\%};
\node[anchor=west, inner sep=0pt, text=cQubit!80!black, font=\sffamily\bfseries\fontsize{6}{6.8}\selectfont] at ([xshift=3pt]v.east) {1.09\%};
\node[anchor=east, inner sep=0pt, text=black!88] at (3.95,-0.8) {Stability, decoded in real time~\cite{caune2026realtime}};
\fill[black!10] (4.05,-0.79) rectangle (6.621,-0.665); \fill[pattern=north east lines, pattern color=black!55] (4.05,-0.79) rectangle (6.621,-0.665); \draw[black!55, line width=0.3pt] (4.05,-0.79) rectangle (6.621,-0.665);
\fill[cQubit] (4.05,-0.935) rectangle (6.62,-0.81);
\node[tiny, anchor=west, inner sep=0pt, text=black!62] (v) at (6.691,-0.8) {28.1\%};
\node[anchor=west, inner sep=0pt, text=cQubit!80!black, font=\sffamily\bfseries\fontsize{6}{6.8}\selectfont] at ([xshift=3pt]v.east) {28\%};
\node[anchor=east, inner sep=0pt, text=black!88] at (3.95,-1.2) {Lattice surgery, wrong parity~\cite{besedin2026surgery}};
\fill[black!10] (4.05,-1.19) rectangle (6.287,-1.065); \fill[pattern=north east lines, pattern color=black!55] (4.05,-1.19) rectangle (6.287,-1.065); \draw[black!55, line width=0.3pt] (4.05,-1.19) rectangle (6.287,-1.065);
\fill[cQubit] (4.05,-1.335) rectangle (6.274,-1.21);
\node[tiny, anchor=west, inner sep=0pt, text=black!62] (v) at (6.357,-1.2) {13.5\%};
\node[anchor=west, inner sep=0pt, text=cQubit!80!black, font=\sffamily\bfseries\fontsize{6}{6.8}\selectfont] at ([xshift=3pt]v.east) {13.1\%};
\node[anchor=east, inner sep=0pt, text=black!88] at (3.95,-1.6) {Cultivation, shots kept~\cite{rosenfeld2026cultivation}};
\fill[black!10] (4.05,-1.59) rectangle (6.048,-1.465); \fill[pattern=north east lines, pattern color=black!55] (4.05,-1.59) rectangle (6.048,-1.465); \draw[black!55, line width=0.3pt] (4.05,-1.59) rectangle (6.048,-1.465);
\fill[cQubit] (4.05,-1.735) rectangle (6.047,-1.61);
\node[tiny, anchor=west, inner sep=0pt, text=black!62] (v) at (6.118,-1.6) {8\%};
\node[anchor=west, inner sep=0pt, text=cQubit!80!black, font=\sffamily\bfseries\fontsize{6}{6.8}\selectfont] at ([xshift=3pt]v.east) {7.98\%};
\node[anchor=east, inner sep=0pt, text=black!88] at (3.95,-2.1) {Surface code, $d{=}5$, per cycle~\cite{bluvstein2026universal}};
\fill[black!10] (4.05,-2.09) rectangle (4.882,-1.965); \fill[pattern=north east lines, pattern color=black!55] (4.05,-2.09) rectangle (4.882,-1.965); \draw[black!55, line width=0.3pt] (4.05,-2.09) rectangle (4.882,-1.965);
\fill[cPrep] (4.05,-2.235) rectangle (4.886,-2.11);
\node[tiny, anchor=west, inner sep=0pt, text=black!62] (v) at (4.956,-2.1) {0.62\%};
\node[anchor=west, inner sep=0pt, text=cPrep!80!black, font=\sffamily\bfseries\fontsize{6}{6.8}\selectfont] at ([xshift=3pt]v.east) {0.625\%};
\node[anchor=east, inner sep=0pt, text=black!88] at (3.95,-2.5) {Logical Bell pair, $d{=}7$~\cite{bluvstein2024logical}};
\fill[black!10] (4.05,-2.49) rectangle (5.834,-2.365); \fill[pattern=north east lines, pattern color=black!55] (4.05,-2.49) rectangle (5.834,-2.365); \draw[black!55, line width=0.3pt] (4.05,-2.49) rectangle (5.834,-2.365);
\fill[cPrep] (4.05,-2.635) rectangle (5.842,-2.51);
\node[tiny, anchor=west, inner sep=0pt, text=black!62] (v) at (5.912,-2.5) {5\%};
\node[anchor=west, inner sep=0pt, text=cPrep!80!black, font=\sffamily\bfseries\fontsize{6}{6.8}\selectfont] at ([xshift=3pt]v.east) {5.09\%};
\node[anchor=east, inner sep=0pt, text=black!88] at (3.95,-3) {Teleportation, infidelity~\cite{ryananderson2024teleportation}};
\fill[black!10] (4.05,-2.99) rectangle (5.518,-2.865); \fill[pattern=north east lines, pattern color=black!55] (4.05,-2.99) rectangle (5.518,-2.865); \draw[black!55, line width=0.3pt] (4.05,-2.99) rectangle (5.518,-2.865);
\fill[cRoute] (4.05,-3.135) rectangle (5.459,-3.01);
\node[tiny, anchor=west, inner sep=0pt, text=black!62] (v) at (5.588,-3) {2.5\%};
\node[anchor=west, inner sep=0pt, text=cRoute!80!black, font=\sffamily\bfseries\fontsize{6}{6.8}\selectfont] at ([xshift=3pt]v.east) {2.2\%};
\node[anchor=east, inner sep=0pt, text=black!88] at (3.95,-3.4) {qLDPC surgery, logical error~\cite{luthra2026pauli}};
\fill[black!10] (4.05,-3.39) rectangle (5.154,-3.265); \fill[pattern=north east lines, pattern color=black!55] (4.05,-3.39) rectangle (5.154,-3.265); \draw[black!55, line width=0.3pt] (4.05,-3.39) rectangle (5.154,-3.265);
\fill[cRoute] (4.05,-3.535) rectangle (5.155,-3.41);
\node[tiny, anchor=west, inner sep=0pt, text=black!62] (v) at (5.225,-3.4) {1.12\%};
\node[anchor=west, inner sep=0pt, text=cRoute!80!black, font=\sffamily\bfseries\fontsize{6}{6.8}\selectfont] at ([xshift=3pt]v.east) {1.13\%};
\draw[cQubit, line width=1.4pt] (0.05,0.19) -- (0.05,-1.79);
\draw[cPrep, line width=1.4pt] (0.05,-1.91) -- (0.05,-2.69);
\draw[cRoute, line width=1.4pt] (0.05,-2.81) -- (0.05,-3.59);
\fill[black!10] (4.05,0.44) rectangle (4.35,0.56); \fill[pattern=north east lines, pattern color=black!55] (4.05,0.44) rectangle (4.35,0.56); \draw[black!55, line width=0.3pt] (4.05,0.44) rectangle (4.35,0.56);
\node[tiny, anchor=west, text=black!80] at (4.39,0.5) {reported in the paper};
\fill[cQubit] (6.3,0.44) rectangle ++(0.1,0.12);
\fill[cPrep] (6.4,0.44) rectangle ++(0.1,0.12);
\fill[cRoute] (6.5,0.44) rectangle ++(0.1,0.12);
\node[anchor=west, inner sep=1pt, text=black!88, font=\sffamily\bfseries\fontsize{6}{6.8}\selectfont] at (6.64,0.5) {design system};
\fill[cQubit] (0.2,0.44) rectangle ++(0.12,0.12);
\node[tiny, anchor=west, text=black!80] (pl) at (0.34,0.5) {transmons};
\fill[cPrep] (1.595,0.44) rectangle ++(0.12,0.12);
\node[tiny, anchor=west, text=black!80] (pl) at (1.735,0.5) {atoms};
\fill[cRoute] (2.57,0.44) rectangle ++(0.12,0.12);
\node[tiny, anchor=west, text=black!80] (pl) at (2.71,0.5) {ions};
\end{tikzpicture}}
\caption{Reported and reproduced error of published experiments.}
\label{fig:reproduce}
\end{figure}
\begin{figure}[t]
\centering
\resizebox{\columnwidth}{!}{\input{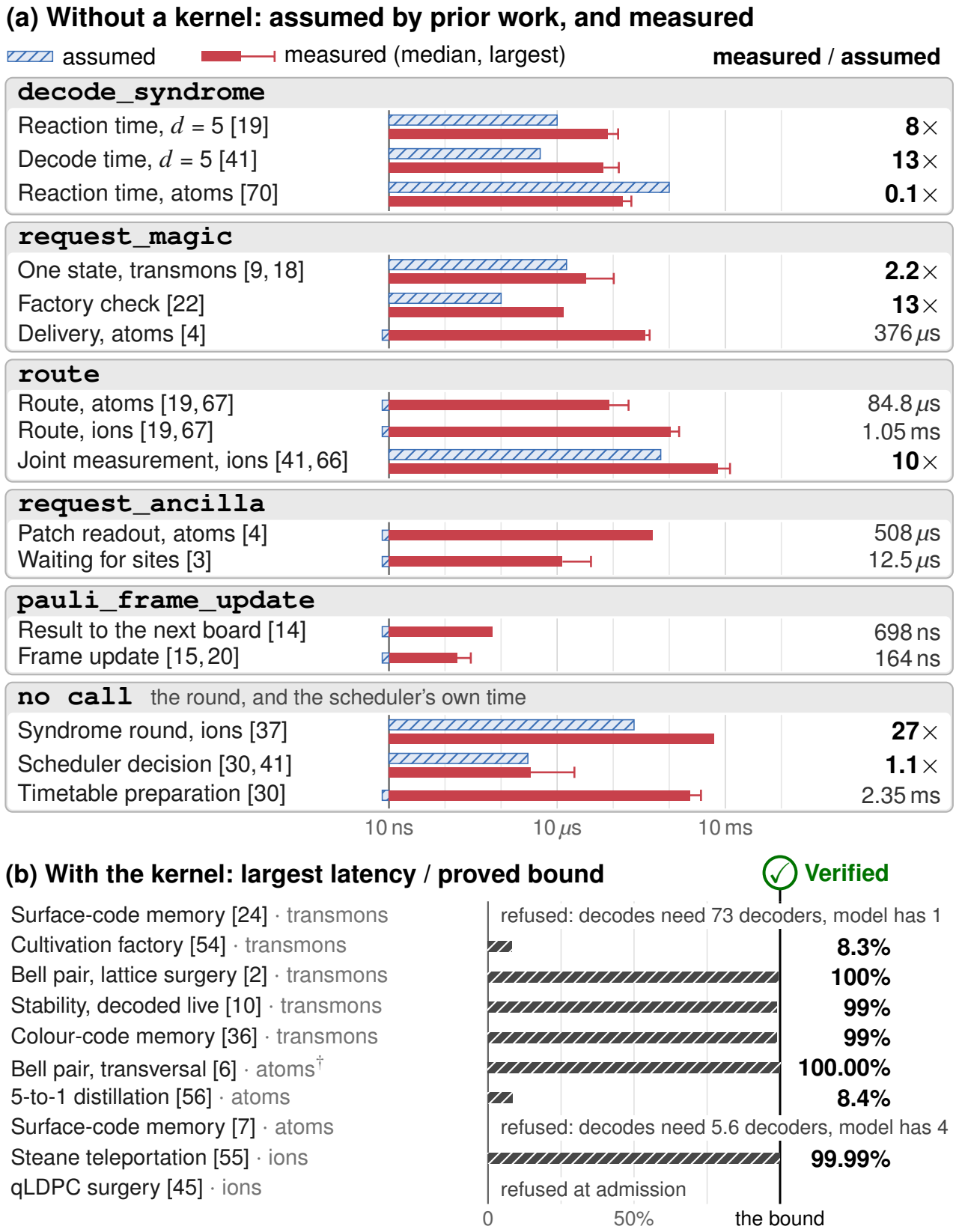}}\\[3pt]
\resizebox{\columnwidth}{!}{\begin{tikzpicture}[font=\sffamily\fontsize{6.5}{7.6}\selectfont,
  head/.style={font=\sffamily\bfseries\fontsize{7.5}{8.6}\selectfont, anchor=base west, inner sep=0pt},
  tiny/.style={inner sep=1pt, text=black!62, font=\sffamily\fontsize{6}{6.8}\selectfont}]
\path (0,0) (8.45,0);
\node[head] at (0,0) {(b) With the kernel: largest latency / proved bound};
\draw[gray!25, line width=0.3pt] (5.238,-0.18) -- (5.238,-3.03);
\draw[gray!25, line width=0.3pt] (5.925,-0.18) -- (5.925,-3.03);
\draw[gray!25, line width=0.3pt] (6.613,-0.18) -- (6.613,-3.03);
\draw[black!60, line width=0.45pt] (4.55,-0.18) -- (4.55,-3.03);
\draw[black, line width=0.6pt] (7.3,-0.18) -- (7.3,-3.03);
\draw[black, line width=0.6pt] (7.3,-0.18) -- (7.3,0.09);
\node[circle, draw=green!45!black, fill=white, text=green!45!black, line width=.8pt, minimum size=8.6pt, inner sep=0pt, font=\sffamily\fontsize{7.6}{8}\selectfont] at (7.3,0.09) {\checkmark};
\node[anchor=west, inner sep=0pt, text=green!45!black, font=\sffamily\bfseries\fontsize{7}{8.1}\selectfont] at (7.522,0.09) {Verified};
\node[tiny, anchor=base, inner sep=0pt] at (4.55,-3.23) {0};
\node[tiny, anchor=base, inner sep=0pt] at (5.925,-3.23) {50\%};
\node[tiny, anchor=base, inner sep=0pt, text=black] at (7.3,-3.23) {the bound};
\node[anchor=west, inner sep=0pt, text=black!90] at (0.05,-0.322) {Surface-code memory~\cite{google2025below} {\color{black!55}$\cdot$ transmons}};
\node[tiny, anchor=west, inner xsep=1.5pt, inner ysep=1pt, fill=white, text=black!75] at (4.61,-0.322) {refused: decodes need 73 decoders, model has 1};
\node[anchor=west, inner sep=0pt, text=black!90] at (0.05,-0.607) {Cultivation factory~\cite{rosenfeld2026cultivation} {\color{black!55}$\cdot$ transmons}};
\fill[black!72] (4.55,-0.657) rectangle (4.776,-0.557);
\fill[pattern=north east lines, pattern color=white] (4.55,-0.657) rectangle (4.776,-0.557);
\node[anchor=east, inner sep=0pt, font=\sffamily\bfseries\fontsize{7}{8}\selectfont] at (8.35,-0.607) {8.3\%};
\node[anchor=west, inner sep=0pt, text=black!90] at (0.05,-0.892) {Bell pair, lattice surgery~\cite{besedin2026surgery} {\color{black!55}$\cdot$ transmons}};
\fill[black!72] (4.55,-0.942) rectangle (7.283,-0.842);
\fill[pattern=north east lines, pattern color=white] (4.55,-0.942) rectangle (7.283,-0.842);
\node[anchor=east, inner sep=0pt, font=\sffamily\bfseries\fontsize{7}{8}\selectfont] at (8.35,-0.892) {100\%};
\node[anchor=west, inner sep=0pt, text=black!90] at (0.05,-1.177) {Stability, decoded live~\cite{caune2026realtime} {\color{black!55}$\cdot$ transmons}};
\fill[black!72] (4.55,-1.227) rectangle (7.266,-1.127);
\fill[pattern=north east lines, pattern color=white] (4.55,-1.227) rectangle (7.266,-1.127);
\node[anchor=east, inner sep=0pt, font=\sffamily\bfseries\fontsize{7}{8}\selectfont] at (8.35,-1.177) {99\%};
\node[anchor=west, inner sep=0pt, text=black!90] at (0.05,-1.462) {Colour-code memory~\cite{lacroix2025colour} {\color{black!55}$\cdot$ transmons}};
\fill[black!72] (4.55,-1.512) rectangle (7.266,-1.412);
\fill[pattern=north east lines, pattern color=white] (4.55,-1.512) rectangle (7.266,-1.412);
\node[anchor=east, inner sep=0pt, font=\sffamily\bfseries\fontsize{7}{8}\selectfont] at (8.35,-1.462) {99\%};
\node[anchor=west, inner sep=0pt, text=black!90] at (0.05,-1.747) {Bell pair, transversal~\cite{bluvstein2024logical} {\color{black!55}$\cdot$ atoms$^\dagger$}};
\fill[black!72] (4.55,-1.797) rectangle (7.3,-1.697);
\fill[pattern=north east lines, pattern color=white] (4.55,-1.797) rectangle (7.3,-1.697);
\node[anchor=east, inner sep=0pt, font=\sffamily\bfseries\fontsize{7}{8}\selectfont] at (8.35,-1.747) {100.00\%};
\node[anchor=west, inner sep=0pt, text=black!90] at (0.05,-2.032) {5-to-1 distillation~\cite{sales2025distillation} {\color{black!55}$\cdot$ atoms}};
\fill[black!72] (4.55,-2.082) rectangle (4.78,-1.982);
\fill[pattern=north east lines, pattern color=white] (4.55,-2.082) rectangle (4.78,-1.982);
\node[anchor=east, inner sep=0pt, font=\sffamily\bfseries\fontsize{7}{8}\selectfont] at (8.35,-2.032) {8.4\%};
\node[anchor=west, inner sep=0pt, text=black!90] at (0.05,-2.317) {Surface-code memory~\cite{bluvstein2026universal} {\color{black!55}$\cdot$ atoms}};
\node[tiny, anchor=west, inner xsep=1.5pt, inner ysep=1pt, fill=white, text=black!75] at (4.61,-2.317) {refused: decodes need 5.6 decoders, model has 4};
\node[anchor=west, inner sep=0pt, text=black!90] at (0.05,-2.602) {Steane teleportation~\cite{ryananderson2024teleportation} {\color{black!55}$\cdot$ ions}};
\fill[black!72] (4.55,-2.652) rectangle (7.299,-2.552);
\fill[pattern=north east lines, pattern color=white] (4.55,-2.652) rectangle (7.299,-2.552);
\node[anchor=east, inner sep=0pt, font=\sffamily\bfseries\fontsize{7}{8}\selectfont] at (8.35,-2.602) {99.99\%};
\node[anchor=west, inner sep=0pt, text=black!90] at (0.05,-2.887) {qLDPC surgery~\cite{luthra2026pauli} {\color{black!55}$\cdot$ ions}};
\node[tiny, anchor=west, inner xsep=1.5pt, inner ysep=1pt, fill=white, text=black!75] at (4.61,-2.887) {refused at admission};
\end{tikzpicture}}
\caption{Assumed and modeled times (a); kernel runs (b).}
\label{fig:gaps}
\end{figure}
We reproduce the \evRepBenchmarks{} published experiments on models built from each paper's device parameters: transmons~\cite{google2025below,lacroix2025colour,besedin2026surgery,caune2026realtime,rosenfeld2026cultivation}, neutral atoms~\cite{bluvstein2024logical,bluvstein2026universal,sales2025distillation} and trapped ions~\cite{ryananderson2024teleportation,luthra2026pauli}.

\paragraph{Timing.}
The design system compiles each circuit to controller firmware for the model of its device and executes it cycle by cycle, classical path included (\S\ref{sec:system}). The firmware schedule fits the model's timing windows in 23 of 28 configurations.

\paragraph{Logical error.}
Figure~\ref{fig:reproduce} sets the error that each of \repLerPapers{} papers reports beside the error of the same circuits in the design system. The noise model starts from the device's stated error rates and fits at most \repLerMaxFree{} scales to the paper's reported numbers: gates, readout and reset, idle, and the final readout. We describe two experiments in detail. Google's below-threshold memory, published in Nature~\cite{google2025below}, stores a logical qubit in surface codes of distance 3, 5 and 7 on a transmon processor. With its matching decoder it reports an error of \repLerMemoryPaper{} per cycle at distance 7, and a suppression of the error by $\Lambda=\repLerMemoryLambdaPaper{}$ for each step of two in distance. The design system runs memories of the same distances and gets \repLerMemoryModel{} per cycle and $\Lambda=\repLerMemoryLambdaModel{}$. The logical processor of Bluvstein et al., also in Nature~\cite{bluvstein2024logical}, entangles two distance-7 surface codes on a neutral-atom array with one transversal CNOT, and measures logical Bell-pair populations of about \repLerAtomBellPopPaper{}. The design system gets \repLerAtomBellPopModel{}. On ions, qLDPC surgery~\cite{luthra2026pauli} fails in \repLerLdpcModel{} of shots against \repLerLdpcPaper{}. \textbf{To conclude, the design system reproduces published experiments on all three platforms: \repLerWithinFive{} of the \repLerPapers{} numbers agree within 5\%, and all within \repLerMaxDiff{}\%.}

\paragraph{Gaps in earlier estimates.}
\label{sec:eval-gaps}
Because the model includes the classical path, it shows where earlier estimates are optimistic. Our audit compares \gAssumptions{} timing assumptions of prior work with the times the models take without the kernel. Figure~\ref{fig:gaps}(a) shows \gShown{} of its \gRows{} rows by system call. Estimates assume a reaction time of 10\,\us{}~\cite{gidney2021how}. On the transmon model, with its slow decoder, the path from the last readout window to the conditioned pulse takes \gReactThreeMid{} at the median and \gReactThreeTop{} at most at distance three, and \gReactFiveMid{} and \gReactFiveTop{} at distance five.

\begin{figure*}[t]
\centering
{\tikzset{every picture/.append style={baseline={(0,0)}}}%
\resizebox{\textwidth}{!}{\begin{tikzpicture}[font=\sffamily\fontsize{6.5}{7.6}\selectfont,
  head/.style={font=\sffamily\bfseries\fontsize{7.5}{8.6}\selectfont, anchor=base west, inner sep=0pt},
  tiny/.style={inner sep=1pt, text=black!62, font=\sffamily\fontsize{6}{6.8}\selectfont},
  val/.style={inner sep=0.6pt, text=black!85, font=\sffamily\fontsize{5.6}{6.4}\selectfont}]
\path (0,0) (7.3,0);
\node[head] at (0,4.13) {(a) Every bounded system call, against its proved bound};
\draw[gray!45, line width=0.3pt] (0.62,0) -- (7.25,0);
\node[tiny, anchor=east, inner sep=0pt] at (0.56,0) {0};
\draw[gray!22, line width=0.3pt] (0.62,0.8) -- (7.25,0.8);
\node[tiny, anchor=east, inner sep=0pt] at (0.56,0.8) {25\%};
\draw[gray!22, line width=0.3pt] (0.62,1.6) -- (7.25,1.6);
\node[tiny, anchor=east, inner sep=0pt] at (0.56,1.6) {50\%};
\draw[gray!22, line width=0.3pt] (0.62,2.4) -- (7.25,2.4);
\node[tiny, anchor=east, inner sep=0pt] at (0.56,2.4) {75\%};
\node[tiny, anchor=south, rotate=90, inner sep=0pt] at (0.02,1.6) {latency / its proved bound};
\fill[cQubit] (0.878,0) rectangle (1.108,3.18);
\fill[pattern=north east lines, pattern color=white] (0.878,0) rectangle (1.108,3.16);
\fill[cPrep] (1.148,0) rectangle (1.378,3.2);
\fill[pattern=north east lines, pattern color=white] (1.148,0) rectangle (1.378,3.2);
\fill[cRoute] (1.418,0) rectangle (1.648,3.2);
\fill[pattern=north east lines, pattern color=white] (1.418,0) rectangle (1.648,3.197);
\node[anchor=north, align=center, inner sep=0pt, font=\ttfamily\fontsize{5.6}{6.3}\selectfont] at (1.283,-0.08) {request\_\\ancilla};
\node[tiny, anchor=north, inner sep=0pt] at (1.283,-0.5) {2{,}251 calls};
\fill[cQubit] (2.204,0) rectangle (2.434,0.312);
\node[val, rotate=90, anchor=west] at (2.319,0.342) {10\%};
\fill[cPrep] (2.474,0) rectangle (2.704,3.2);
\fill[pattern=north east lines, pattern color=white] (2.474,0) rectangle (2.704,2.613);
\fill[cRoute] (2.744,0) rectangle (2.974,3.2);
\fill[pattern=north east lines, pattern color=white] (2.744,0) rectangle (2.974,2.775);
\node[anchor=north, align=center, inner sep=0pt, font=\ttfamily\fontsize{5.6}{6.3}\selectfont] at (2.609,-0.08) {rout\_\\route};
\node[tiny, anchor=north, inner sep=0pt] at (2.609,-0.5) {5{,}420 calls};
\fill[cQubit] (3.53,0) rectangle (3.76,3.192);
\fill[pattern=north east lines, pattern color=white] (3.53,0) rectangle (3.76,0.037);
\fill[cPrep] (3.8,0) rectangle (4.03,3.139);
\fill[pattern=north east lines, pattern color=white] (3.8,0) rectangle (4.03,0.021);
\fill[cRoute] (4.07,0) rectangle (4.3,3.199);
\fill[pattern=north east lines, pattern color=white] (4.07,0) rectangle (4.3,3.083);
\node[anchor=north, align=center, inner sep=0pt, font=\ttfamily\fontsize{5.6}{6.3}\selectfont] at (3.935,-0.08) {request\_\\magic};
\node[tiny, anchor=north, inner sep=0pt] at (3.935,-0.5) {2{,}336 calls};
\fill[cQubit] (4.856,0) rectangle (5.086,0.975);
\fill[pattern=north east lines, pattern color=white] (4.856,0) rectangle (5.086,0.131);
\node[val, rotate=90, anchor=west] at (4.971,1.005) {31\%};
\fill[cPrep] (5.126,0) rectangle (5.356,0.421);
\fill[pattern=north east lines, pattern color=white] (5.126,0) rectangle (5.356,0.106);
\node[val, rotate=90, anchor=west] at (5.241,0.451) {14\%};
\fill[cRoute] (5.396,0) rectangle (5.626,0.564);
\fill[pattern=north east lines, pattern color=white] (5.396,0) rectangle (5.626,0.106);
\node[val, rotate=90, anchor=west] at (5.511,0.594) {18\%};
\node[anchor=north, align=center, inner sep=0pt, font=\ttfamily\fontsize{5.6}{6.3}\selectfont] at (5.261,-0.08) {decode\_\\syndrome};
\node[tiny, anchor=north, inner sep=0pt] at (5.261,-0.5) {1{,}534 calls};
\fill[cQubit] (6.182,0) rectangle (6.412,2.582);
\fill[pattern=north east lines, pattern color=white] (6.182,0) rectangle (6.412,1.756);
\node[val, rotate=90, anchor=west] at (6.297,2.612) {81\%};
\fill[cPrep] (6.452,0) rectangle (6.682,3.192);
\fill[pattern=north east lines, pattern color=white] (6.452,0) rectangle (6.682,1.794);
\fill[cRoute] (6.722,0) rectangle (6.952,2.676);
\fill[pattern=north east lines, pattern color=white] (6.722,0) rectangle (6.952,1.794);
\node[val, rotate=90, anchor=west] at (6.837,2.706) {84\%};
\node[anchor=north, align=center, inner sep=0pt, font=\ttfamily\fontsize{5.6}{6.3}\selectfont] at (6.587,-0.08) {pauli\_\\frame\_update};
\node[tiny, anchor=north, inner sep=0pt] at (6.587,-0.5) {1{,}292 calls};
\draw[cBound, line width=0.9pt] (0.62,3.2) -- (7.25,3.2);
\node[tiny, anchor=east, inner sep=0pt, text=cBound] at (0.56,3.2) {100\%};
\node[anchor=east, inner sep=0pt, text=green!45!black, font=\sffamily\bfseries\fontsize{6.6}{7.4}\selectfont] at (7.25,3.48) {proved bound};
\node[circle, draw=green!45!black, fill=white, text=green!45!black, line width=.7pt, minimum size=7.4pt, inner sep=0pt, font=\sffamily\fontsize{6.6}{7}\selectfont] at (5.63,3.48) {\checkmark};
\fill[cQubit] (0.62,3.68) rectangle (0.82,3.8);
\node[anchor=west, inner sep=0pt] at (0.87,3.74) {transmons};
\fill[cPrep] (2.172,3.68) rectangle (2.372,3.8);
\node[anchor=west, inner sep=0pt] at (2.422,3.74) {atoms};
\fill[cRoute] (3.252,3.68) rectangle (3.452,3.8);
\node[anchor=west, inner sep=0pt] at (3.502,3.74) {ions};
\fill[black!55] (4.214,3.68) rectangle (4.414,3.8);
\node[anchor=west, inner sep=0pt] at (4.464,3.74) {largest};
\fill[black!55] (5.53,3.68) rectangle (5.73,3.8);
\fill[pattern=north east lines, pattern color=white] (5.53,3.68) rectangle (5.73,3.8);
\node[anchor=west, inner sep=0pt] at (5.78,3.74) {median};
\node[tiny, anchor=north west, inner sep=0pt] at (0.62,-0.74) {over its bound: 0 of 12{,}935 calls; largest share 99.9999\%; \texttt{release\_ancilla}: bound 0 (102)};
\end{tikzpicture}\hspace{0.35cm}\begin{tikzpicture}[font=\sffamily\fontsize{6.5}{7.6}\selectfont,
  head/.style={font=\sffamily\bfseries\fontsize{7.5}{8.6}\selectfont, anchor=base west, inner sep=0pt},
  tiny/.style={inner sep=1pt, text=black!62, font=\sffamily\fontsize{6}{6.8}\selectfont},
  val/.style={inner sep=0.6pt, text=black!85, font=\sffamily\fontsize{5.6}{6.4}\selectfont}]
\path (0,0) (4.3,0);
\node[head] at (0,4.13) {(b) The code block its waits cost most};
\draw[gray!45, line width=0.3pt] (0.62,0) -- (4.25,0);
\node[tiny, anchor=east, inner sep=0pt] at (0.56,0) {0.01\%};
\draw[gray!22, line width=0.3pt] (0.62,0.8) -- (4.25,0.8);
\node[tiny, anchor=east, inner sep=0pt] at (0.56,0.8) {0.1\%};
\draw[gray!22, line width=0.3pt] (0.62,1.6) -- (4.25,1.6);
\node[tiny, anchor=east, inner sep=0pt] at (0.56,1.6) {1\%};
\draw[gray!22, line width=0.3pt] (0.62,2.4) -- (4.25,2.4);
\node[tiny, anchor=east, inner sep=0pt] at (0.56,2.4) {10\%};
\draw[gray!22, line width=0.3pt] (0.62,3.2) -- (4.25,3.2);
\node[tiny, anchor=east, inner sep=0pt] at (0.56,3.2) {100\%};
\node[tiny, anchor=south, rotate=90, inner sep=0pt] at (0.02,1.6) {simulated LER of the code block};
\fill[black!30] (0.775,0) rectangle (1.04,1.344);
\fill[cDec] (1.075,0) rectangle (1.34,2.718);
\fill[cBound!22, draw=cBound, line width=0.3pt] (1.375,0) rectangle (1.64,3.199);
\fill[pattern=north east lines, pattern color=cBound] (1.375,0) rectangle (1.64,3.199);
\node[val, rotate=90, anchor=west, text=cDec!85!black] at (1.205,2.748) {$\times$52};
\node[val, rotate=90, anchor=east, fill=white, inner sep=0.8pt, text=green!35!black] at (1.505,3.149) {$\times$208};
\node[anchor=north, inner sep=0pt] at (1.225,-0.08) {transmons};
\node[tiny, anchor=north, inner sep=0pt] at (1.225,-0.3) {cited $T_1,T_2$};
\fill[black!30] (1.985,0) rectangle (2.25,1.885);
\fill[cDec] (2.285,0) rectangle (2.55,1.889);
\fill[cBound!22, draw=cBound, line width=0.3pt] (2.585,0) rectangle (2.85,1.941);
\fill[pattern=north east lines, pattern color=cBound] (2.585,0) rectangle (2.85,1.941);
\node[val, rotate=90, anchor=west, text=cDec!85!black] at (2.415,1.919) {$\times$1.0};
\node[val, rotate=90, anchor=west, text=green!35!black] at (2.715,1.971) {$\times$1.2};
\node[anchor=north, inner sep=0pt] at (2.435,-0.08) {atoms};
\node[tiny, anchor=north, inner sep=0pt] at (2.435,-0.3) {cited $T_2$};
\fill[black!30] (3.195,0) rectangle (3.46,1.256);
\fill[cDec] (3.495,0) rectangle (3.76,1.822);
\fill[cBound!22, draw=cBound, line width=0.3pt] (3.795,0) rectangle (4.06,3.124);
\fill[pattern=north east lines, pattern color=cBound] (3.795,0) rectangle (4.06,3.124);
\node[val, rotate=90, anchor=west, text=cDec!85!black] at (3.625,1.852) {$\times$5.1};
\node[val, rotate=90, anchor=east, fill=white, inner sep=0.8pt, text=green!35!black] at (3.925,3.074) {$\times$216};
\node[anchor=north, inner sep=0pt] at (3.645,-0.08) {ions};
\node[tiny, anchor=north, inner sep=0pt] at (3.645,-0.3) {with heating};
\fill[black!30] (0.62,3.68) rectangle (0.82,3.8);
\node[anchor=west, inner sep=0pt] at (0.87,3.74) {no wait};
\fill[cDec] (1.936,3.68) rectangle (2.136,3.8);
\node[anchor=west, inner sep=0pt] at (2.186,3.74) {kernel's run};
\fill[cBound!22, draw=cBound, line width=0.3pt] (0.62,3.42) rectangle (0.82,3.54);
\fill[pattern=north east lines, pattern color=cBound] (0.62,3.42) rectangle (0.82,3.54);
\node[anchor=west, inner sep=0pt] at (0.87,3.48) {every wait at the deadline $g$};
\node[tiny, anchor=north west, inner sep=0pt] at (0.62,-0.55) {per platform, the code block whose waits cost most};
\end{tikzpicture}\hspace{0.35cm}\input{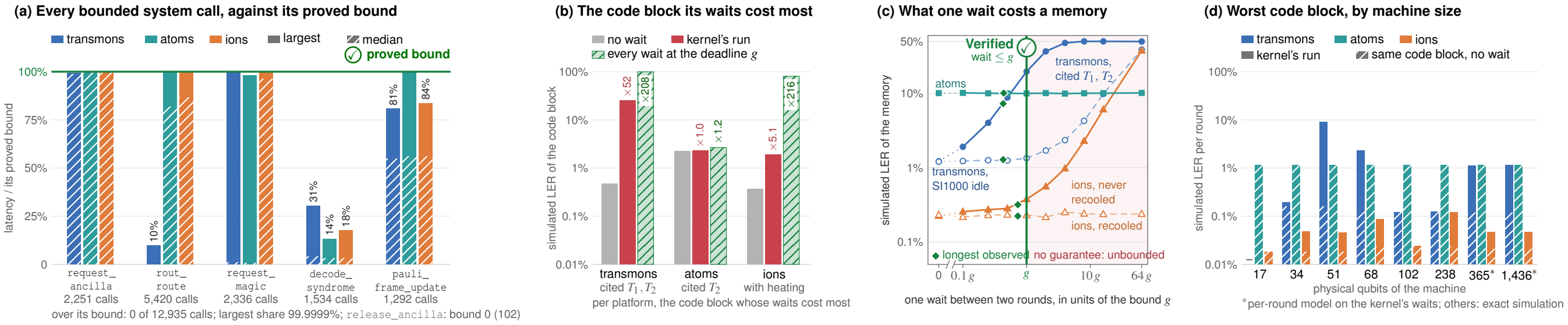}\hspace{0.3cm}\begin{tikzpicture}[font=\sffamily\fontsize{6.5}{7.6}\selectfont,
  head/.style={font=\sffamily\bfseries\fontsize{7.5}{8.6}\selectfont, anchor=base west, inner sep=0pt},
  tiny/.style={inner sep=1pt, text=black!62, font=\sffamily\fontsize{6}{6.8}\selectfont},
  val/.style={inner sep=0.6pt, text=black!85, font=\sffamily\fontsize{5.6}{6.4}\selectfont}]
\path (0,0) (5.6,0);
\node[head] at (0,4.13) {(d) Worst code block, by machine size};
\draw[gray!45, line width=0.3pt] (0.62,0) -- (5.55,0);
\node[tiny, anchor=east, inner sep=0pt] at (0.56,0) {0.01\%};
\draw[gray!22, line width=0.3pt] (0.62,0.8) -- (5.55,0.8);
\node[tiny, anchor=east, inner sep=0pt] at (0.56,0.8) {0.1\%};
\draw[gray!22, line width=0.3pt] (0.62,1.6) -- (5.55,1.6);
\node[tiny, anchor=east, inner sep=0pt] at (0.56,1.6) {1\%};
\draw[gray!22, line width=0.3pt] (0.62,2.4) -- (5.55,2.4);
\node[tiny, anchor=east, inner sep=0pt] at (0.56,2.4) {10\%};
\draw[gray!22, line width=0.3pt] (0.62,3.2) -- (5.55,3.2);
\node[tiny, anchor=east, inner sep=0pt] at (0.56,3.2) {100\%};
\node[tiny, anchor=south, rotate=90, inner sep=0pt] at (0.02,1.6) {simulated LER per round};
\node[val, anchor=south] at (0.753,0) {--};
\fill[cPrep] (0.848,0) rectangle (0.978,1.646);
\fill[pattern=north east lines, pattern color=white] (0.848,0) rectangle (0.978,1.646);
\fill[cRoute] (1.008,0) rectangle (1.138,0.212);
\fill[pattern=north east lines, pattern color=white] (1.008,0) rectangle (1.138,0.212);
\node[anchor=north, inner sep=0pt] at (0.928,-0.08) {17};
\fill[cQubit] (1.304,0) rectangle (1.434,1.032);
\fill[pattern=north east lines, pattern color=white] (1.304,0) rectangle (1.434,0.963);
\fill[cPrep] (1.464,0) rectangle (1.594,1.65);
\fill[pattern=north east lines, pattern color=white] (1.464,0) rectangle (1.594,1.646);
\fill[cRoute] (1.624,0) rectangle (1.754,0.547);
\fill[pattern=north east lines, pattern color=white] (1.624,0) rectangle (1.754,0.212);
\node[anchor=north, inner sep=0pt] at (1.544,-0.08) {34};
\fill[cQubit] (1.921,0) rectangle (2.051,2.368);
\fill[pattern=north east lines, pattern color=white] (1.921,0) rectangle (2.051,0.963);
\fill[cPrep] (2.081,0) rectangle (2.211,1.652);
\fill[pattern=north east lines, pattern color=white] (2.081,0) rectangle (2.211,1.648);
\fill[cRoute] (2.241,0) rectangle (2.371,0.523);
\fill[pattern=north east lines, pattern color=white] (2.241,0) rectangle (2.371,0.212);
\node[anchor=north, inner sep=0pt] at (2.161,-0.08) {51};
\fill[cQubit] (2.537,0) rectangle (2.667,1.889);
\fill[pattern=north east lines, pattern color=white] (2.537,0) rectangle (2.667,0.888);
\fill[cPrep] (2.697,0) rectangle (2.827,1.651);
\fill[pattern=north east lines, pattern color=white] (2.697,0) rectangle (2.827,1.649);
\fill[cRoute] (2.857,0) rectangle (2.987,0.745);
\fill[pattern=north east lines, pattern color=white] (2.857,0) rectangle (2.987,0.291);
\node[anchor=north, inner sep=0pt] at (2.777,-0.08) {68};
\fill[cQubit] (3.153,0) rectangle (3.283,0.87);
\fill[pattern=north east lines, pattern color=white] (3.153,0) rectangle (3.283,0.87);
\fill[cPrep] (3.313,0) rectangle (3.443,1.65);
\fill[pattern=north east lines, pattern color=white] (3.313,0) rectangle (3.443,1.65);
\fill[cRoute] (3.473,0) rectangle (3.603,0.301);
\fill[pattern=north east lines, pattern color=white] (3.473,0) rectangle (3.603,0.301);
\node[anchor=north, inner sep=0pt] at (3.393,-0.08) {102};
\fill[cQubit] (3.769,0) rectangle (3.899,0.871);
\fill[pattern=north east lines, pattern color=white] (3.769,0) rectangle (3.899,0.871);
\fill[cPrep] (3.929,0) rectangle (4.059,1.651);
\fill[pattern=north east lines, pattern color=white] (3.929,0) rectangle (4.059,1.651);
\fill[cRoute] (4.089,0) rectangle (4.219,0.862);
\fill[pattern=north east lines, pattern color=white] (4.089,0) rectangle (4.219,0.293);
\node[anchor=north, inner sep=0pt] at (4.009,-0.08) {238};
\fill[cQubit] (4.386,0) rectangle (4.516,1.635);
\fill[pattern=north east lines, pattern color=white] (4.386,0) rectangle (4.516,0.859);
\fill[cPrep] (4.546,0) rectangle (4.676,1.649);
\fill[pattern=north east lines, pattern color=white] (4.546,0) rectangle (4.676,1.647);
\fill[cRoute] (4.706,0) rectangle (4.836,0.538);
\fill[pattern=north east lines, pattern color=white] (4.706,0) rectangle (4.836,0.253);
\node[anchor=north, inner sep=0pt] at (4.626,-0.08) {365$^\ast$};
\fill[cQubit] (5.002,0) rectangle (5.132,1.649);
\fill[pattern=north east lines, pattern color=white] (5.002,0) rectangle (5.132,0.859);
\fill[cPrep] (5.162,0) rectangle (5.292,1.649);
\fill[pattern=north east lines, pattern color=white] (5.162,0) rectangle (5.292,1.647);
\fill[cRoute] (5.322,0) rectangle (5.452,0.538);
\fill[pattern=north east lines, pattern color=white] (5.322,0) rectangle (5.452,0.253);
\node[anchor=north, inner sep=0pt] at (5.242,-0.08) {1{,}436$^\ast$};
\node[tiny, anchor=north] at (3.085,-0.28) {physical qubits of the machine};
\fill[cQubit] (0.62,3.68) rectangle (0.82,3.8);
\node[anchor=west, inner sep=0pt] at (0.87,3.74) {transmons};
\fill[cPrep] (2.172,3.68) rectangle (2.372,3.8);
\node[anchor=west, inner sep=0pt] at (2.422,3.74) {atoms};
\fill[cRoute] (3.252,3.68) rectangle (3.452,3.8);
\node[anchor=west, inner sep=0pt] at (3.502,3.74) {ions};
\fill[black!55] (0.62,3.42) rectangle (0.82,3.54);
\node[anchor=west, inner sep=0pt] at (0.87,3.48) {kernel's run};
\fill[black!55] (2.526,3.42) rectangle (2.726,3.54);
\fill[pattern=north east lines, pattern color=white] (2.526,3.42) rectangle (2.726,3.54);
\node[anchor=west, inner sep=0pt] at (2.776,3.48) {same code block, no wait};
\node[tiny, anchor=north west, inner sep=0pt] at (0.62,-0.55) {$^\ast$per-round model on the kernel's waits; others: exact simulation};
\end{tikzpicture}}}
\caption{The proved bounds in the suite's runs (a), the LER they cap (b, c), and the worst code block by machine size (d).}
\label{fig:bounds}
\end{figure*}

\subsection{Verified bounds and logical error rate}
\label{sec:eval-verified}

\paragraph{System calls.}
\label{sec:eval-bounds}
\S\ref{sec:ft} bounds when a system call of a reserving process ends, and the suite evaluates each bound on the stored trace. Of 28,652 system calls in the kernel runs, \evCalls{} from \evRunsWithKernel{} benchmarks have a proved bound, and none exceeds it. Figure~\ref{fig:bounds}(a) divides the latency of each call on the control-system model by the call's own proved bound, which differs from call to call. For each system call on each platform, the bar is the largest share and its hatched part the median. A call over its bound would rise above the green line at 100\%. None does: the largest share is 99.9999\%. Figure~\ref{fig:gaps}(b) gives, for each published experiment under the kernel, the largest latency as a share of its bound. The two published factories delivered \evFactoryRequests{} magic states in \evFactoryKernelRuns{} kernel runs each, all within the latency bound $L$, the slowest at \evFactoryMaxRatio{} of it. Of ten published experiments, \evRepWithKernel{} reserve and \evRepRefused{} are refused: two memories~\cite{google2025below,bluvstein2026universal} for decoder capacity, and an ion experiment~\cite{luthra2026pauli} whose ion waits have no proved bound. On the stress machines, two of four processes reserve: their \evStressCalls{} calls stay within their bounds while the other two compete. \textbf{To conclude, every system call with a proved bound finishes within it, on all three platforms: \sys{} satisfies requirements~\blackcircled{1} and~\blackcircled{2}.}

\paragraph{Deadlines and traces.}
\label{sec:eval-guarantees}
In 17 kernel runs on each platform's machine declaration, all 844 rounds start by their fault-tolerant deadline. An independent checker of capacity, quotas and statement order passes on all \psRuns{} kernel runs of the process study. The compiled C code emits the trace of $K$, event for event, in \vSameLog{} runs.

\paragraph{Kernel decision time.}
\label{sec:eval-where}
Theorem~\ref{thm:ft} takes a declared worst-case time for each kind of kernel decision as an assumption. We time the kernel's C code in gem5~\cite{binkert2011gem5} on a model of the board's processor, an in-order 1.33\,GHz core, and charge the cited latency between processor and FPGA~\cite{nappi2026latency} in both directions. On 297 random workloads, all 18,974 decisions finish within their declared time. On transmons a decision takes longer than one round, so the kernel computes the timetable in advance (\S\ref{sec:implementation}).

\paragraph{Effect of bounded waits on the LER.}
\label{sec:eval-ler}
A wait is idle time for the qubits of a code block, so a bound on the wait caps the error that a schedule can add. We simulate this cap under the noise model above.

We simulate each of the \lerCapBlocks{} code blocks of the suite's reserving processes three times: with no wait, with the waits of its kernel run, and with every wait stretched to the fault-tolerant deadline $g$, the longest that Theorem~\ref{thm:ft} allows. Figure~\ref{fig:bounds}(b) shows, on each platform, the code block whose kernel waits cost the most. No code block is over this cap beyond sampling error, as no call is over its bound in panel~(a). With cited transmon coherence, waits of $g$ raise the LER of the median code block \lerCapAtTwirl{}$\times$, and the kernel's own waits raise it at most \lerCapRunTwirl{}$\times$.

Panel~(c) shows where the cap comes from: one wait between two rounds of a 20-round memory, on each platform's noise model. Theorem~\ref{thm:ft} keeps every wait of a reserving process left of the green line; the diamonds are the longest waits we observed, 0.43 to 0.73 of $g$. With cited transmon coherence $g$ is $0.3\,T_1$, and one such wait already costs \lerAtGTwirl{} against \lerZeroTwirl{}: there the machine needs a shorter gap.

Panel~(d) takes the worst code block of the reserving processes on each machine, from \mlSmallest{} to \mlLargest{} physical qubits. Each bar is its LER per round in \sys{}'s run, and its hatched part is the same code block with no wait. The worst code block does not grow with the machine: the largest is on a 51-qubit machine. \textbf{Thus, in simulation, \sys{} keeps the LER of every reserving code block under a cap known at admission, on up to \mlLargest{} physical qubits.}

\begin{figure*}[t]
\centering
\resizebox{\textwidth}{!}{\input{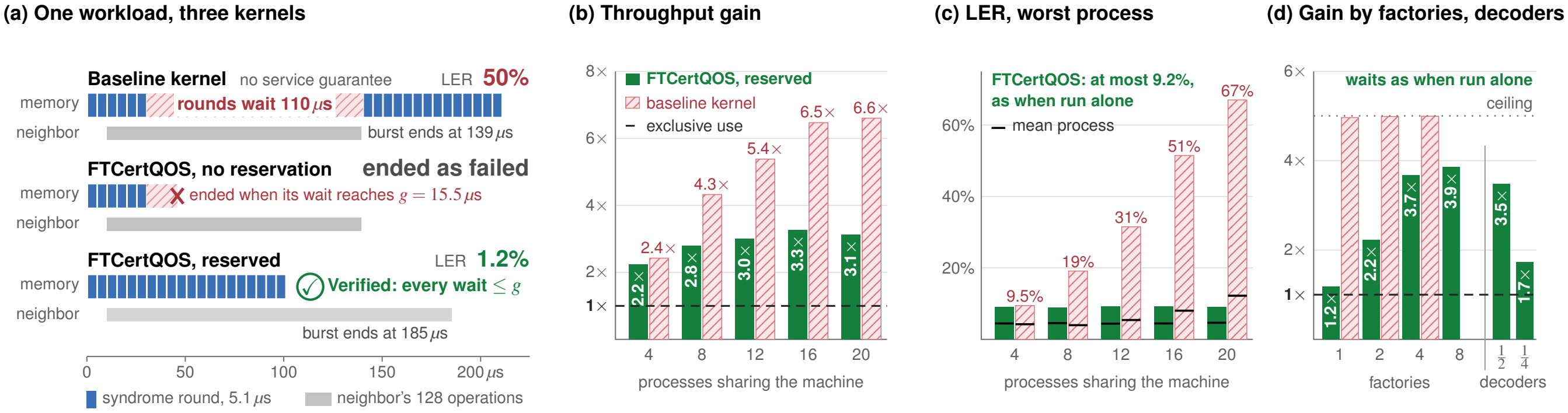}}
\caption{Sharing the machine: one workload (a), throughput (b), logical error (c), and factories and decoders (d).}
\label{fig:ler}
\end{figure*}

\subsection{Multitasking: throughput and fidelity}
\label{sec:eval-processes}
Today a fault-tolerant experiment owns its machine. Our reference is therefore \emph{exclusive use}: the processes of a workload run one at a time, each alone on the machine. The \emph{throughput gain} of a kernel is the time of exclusive use over the time in which the kernel completes the same workload.

\paragraph{Throughput and fidelity.}
We draw \lerMixWorkloads{} workloads of 4 to 20 processes at random from memories, Bell and GHZ states and $T$ gates, on the transmon machine. \sys{} completes them \mtGain{}$\times$ sooner than exclusive use on average, from \mtGainSmall{}$\times$ at 4 processes to \mtGainBest{}$\times$ at \mtGainBestN{} (Figure~\ref{fig:ler}(b)). All \lerMixProcs{} processes reserve, and every run satisfies the hypotheses of Theorem~\ref{thm:ft}. Each process has exactly the waits of its run alone. The noise model depends on the schedule only through these waits, so its simulated LER equals that of exclusive use (panel~c). Admission pays for this: it queues \lerMixQueued{} processes before they hold any qubit, where waiting costs no error. \textbf{Thus, we claim that \sys{} achieves \mtGain{}$\times$ the throughput of exclusive use while every process keeps the waits of its exclusive run: \sys{} satisfies requirement~\blackcircled{3}.}

\paragraph{Baseline kernel without guarantees.}
The \emph{baseline kernel} is \sys{}'s C kernel with its three guarantees switched off: no maintenance load at admission, no reservation and no deadline. It gains \mtGainBase{}$\times$, more than \sys{}: it admits every process at once and shares factories without a bound. It pays in fidelity. The LER of its worst process grows with the load, from \lerMixWorstBaseSmall{} at \lerMixSmall{} processes to \lerMixWorstBaseLarge{} at \lerMixLarge{}, where \sys{} stays at \lerMixWorstOursHigh{} or less. Figure~\ref{fig:ler}(a) shows the mechanism in one workload, from each kernel's trace: a memory of 20 rounds shares the machine with a neighbor that issues a burst of \lerExBurst{} operations. Under the baseline the memory's rounds wait \lerExWait{} and its LER rises from \lerNoWait{} to \lerExBase{}. \sys{} without a reservation ends the memory as failed when its wait reaches $g=\lerG{}$: an explicit failure, not a silently corrupted state.

\paragraph{Capacity and scheduling policy.}
\sys{} reserves a magic-state factory for a process that needs one, so programs that consume magic states run almost in sequence on a machine with one factory: \mtFacOne{}$\times$ at \mtFacN{} processes, mean of three platforms (Figure~\ref{fig:ler}(d)). This machine has \scaleQubits{} physical qubits, and its worst code block has an LER of \mlIonRun{} per round on ions and \mlTransmonRun{} on transmons (Figure~\ref{fig:bounds}(d)). A second factory gives \mtFacTwo{}$\times$, four give \mtFacFour{}$\times$ and eight \mtFacEight{}$\times$, where SJF admission on one factory still gives \mtFacSjfOne{}$\times$. Decoders limit throughput in the same way: with eight factories, half of the decoder slots give \mtDecHalf{}$\times$ and a quarter give \mtDecQuarter{}$\times$. The longest program sets the ceiling (dotted). In every cell of this study, each reserving process has exactly the waits of its exclusive run. The order of admission moves turnaround, not throughput: over \polWorkloads{} workloads of \polProcesses{} processes on three platforms, SJF admission shortens mean turnaround by \polSjfAdmitTurnaround{}\% and lengthens the makespan by 3\%, LJF admission does the opposite, and SJF dispatch changes neither. Quotas of sites matter as much: on \psPairs{} pairs of programs on the fewest sites that fit both, granting sites first come, first served deadlocks \psGreedyDL{} pairs, and the kernel's quotas deadlock none.

\section{Related work}
\label{sec:related}
\paragraph{Quantum operating systems.}
QOS~\cite{giortamis2024qos}, HyperQ~\cite{tao2025quantum}, HALO~\cite{ye2026halo} and QNodeOS~\cite{qnodeos2025} schedule or multiplex circuits without error correction. \sys{} owes a waiting process syndrome rounds and decoding for each of its code blocks. Figure~\ref{fig:comparison} lists the features each system reports, with a cross for one it does not: classical control there includes decoders and data links, and quantum control includes qubits, gates and routes.

\paragraph{Resource estimation and FT architectures.}
Resource estimates count logical time steps, with reaction time, factory output rate and routing space as parameters~\cite{Litinski_2019,gidney2021how,beverland2022assessing,vandam2023azure,harrigan2024qualtran}.

\paragraph{Verified kernels.}
seL4 proves that a microkernel's C refines an abstract specification~\cite{klein2009sel4,klein2014comprehensive,sewell2013translation}. CertiKOS proves contextual refinement of a concurrent kernel in layers~\cite{gu2016certikos}. \sys{} borrows the refinement to C and the layers (\S\ref{sec:proof-stack}). Reserved budgets come from capacity reserves~\cite{mercer1994reserves} and seL4's scheduling contexts~\cite{lyons2018scheduling}. New in \sys{}: a waiting process still needs recurring syndrome rounds and decoding. For a process that reserves, the kernel must keep the fault-tolerant deadline of each allocated code block (Theorem~\ref{thm:ft}).

\section{Conclusion}
To our knowledge, \sys{} is the first operating system that meets the three requirements of fault-tolerant quantum computation: fault-tolerance services as system calls, hardware portability, and timely service under sharing. We show that its verified bounds hold for all \evCalls{} bounded system calls on three platforms, that it completes workloads \mtGain{}$\times$ sooner than exclusive use, and that it scales to \scaleProcs{} processes on \scaleQubits{} physical qubits. Thus, \sys{} paves the way for operating systems of large-scale fault-tolerant quantum computers. We leave testing \sys{} on real quantum hardware as future work.

\paragraph{Use of AI.}
Directed by the authors, AI agents helped implement the artifact, run the experiments and write the Lean proofs.
\section{Artifact}
The implementation is available as an artifact, \url{https://anonymous.4open.science/r/FortiQ-EE24/}. The code of the website is contained in the artifact.
\bibliographystyle{plain}
\bibliography{ref}
\end{document}